\documentclass{aa}

\usepackage{graphicx}
\usepackage{txfonts}
\usepackage{xcolor}
\usepackage{tikz}
\usetikzlibrary{positioning,calc,arrows.meta}

\providecommand{\Msun}{\ensuremath{M_{\odot}}}
\providecommand{\Rsun}{\ensuremath{R_{\odot}}}
\providecommand{\Msunyr}{\ensuremath{M_{\odot}\,\mathrm{yr^{-1}}}}
\providecommand{\kms}{\ensuremath{\mathrm{km\,s^{-1}}}}

\newcommand{\opt}[1]{\texttt{#1}}

\begin{document}

   \title{XCAPE: A code for synthesizing thermal X-ray emission from unresolved radiative shocks in colliding-wind binaries}

   \subtitle{}

   \author{S.\,Orlando\inst{1}
          \and
          K.\,Anastasopoulou\inst{1}
          \and
          I.\,Pillitteri\inst{1}
          \and
          E.\,Flaccomio\inst{1}
          \and
          M.\,Kopsacheili\inst{2}
          \and
          O.\,Petruk\inst{1,3}
          \and
          M.\,Guarcello\inst{1}
          }

   \institute{INAF -- Osservatorio Astronomico di Palermo, Piazza del Parlamento 1, I-90134 Palermo, Italy\\
              \email{salvatore.orlando@inaf.it}
              \and Institut de Ciències de l’Espai (ICE), Consejo Superior de Investigaciones Científicas (CSIC), Barcelona, Spain
              \and
              Institute for Applied Problems in Mechanics and Mathematics, National Academy of Sciences of Ukraine, Naukova St. 3-b, 79060 Lviv, Ukraine
             }

   \date{Received XXX; accepted XXX}

\abstract
{In close massive binaries, shocks in the wind-collision region (WCR) can cool over distances smaller than the cells of 3D non-relativistic (magneto)hydrodynamic simulations. Synthetic X-ray spectra may therefore miss this rapidly cooling plasma. We present XCAPE, a code that reconstructs the thermal X-ray emission of colliding-wind binaries by adding to the emission of the plasma resolved by the simulation grid that of the unresolved cooling layers behind the shocks (sub-grid emission). XCAPE locates the shocks along rays cast from the stars, divides them into surface elements, and models the cooling layer behind each element as a steady 1D flow, out of electron--ion temperature and ionization equilibrium. It also computes the absorption through the structured WCR. We validate the method against 1D and 2D calculations and two 3D O+O binaries, one adiabatic and one partially radiative. The cooling-layer model reproduces time-dependent 1D HD calculations within 1\%, and the shock elements recover the kinetic power entering the shocks within $\approx2\%$. In strongly radiative 2D models, where the WCR collapses into a cold, dense shell a few cells thick, the grid produces no X-ray emission, whereas the sub-grid emission converges within 5\%. In the adiabatic model, the grid luminosity agrees with previous results within 2\%, while unresolved shocks in the outer WCR increase the intrinsic emission by 66\%. In the partially radiative model, the luminosity decreases by 27--43\% when the cell size is halved to the finest resolution, and, with post-shock temperatures near the lower edge of the X-ray band, the count rate scales approximately as the 4.5 power of the shock velocity. In our tests, XCAPE robustly captures lightcurve feature phases and emitting and absorbing structures, whereas the luminosity of this model is uncertain by a factor of $\approx 2$, owing to the unconverged shock dynamics, the shock-velocity estimate, and the escape time.}


\titlerunning{XCAPE: X-rays from unresolved radiative shocks in CWBs}
\authorrunning{S. Orlando et~al.}

   \maketitle

\section{Introduction}
\label{sect:intro}

The collision of the supersonic winds of massive binary stars creates a wind-collision region (WCR) bounded by two shocks, which heat the plasma to temperatures of $10^7$--$10^8$\,K, making colliding-wind binaries (CWBs) bright and variable X-ray sources \citep[e.g.,][]{Stevens1992, Pittard2009, RauwNaze2016}. Their X-ray emission depends on the wind parameters (mass-loss rates and pre-shock velocities), the orbital configuration, and the distribution of absorbing material along the line of sight (LoS). X-ray spectra and lightcurves therefore provide valuable diagnostics of the stellar winds and their interaction.

The geometry and dynamics of the WCR, shaped by orbital motion and hydrodynamic instabilities, determine the distribution of emitting plasma and the absorbing columns along the LoS, thereby controlling the observed X-ray emission and its variability. Modeling these observables requires multidimensional (magneto)hydrodynamic (MHD/HD) simulations followed by X-ray spectral synthesis \citep[e.g.,][]{Stevens1992, Pittard2009, Parkin2009, Parkin2011, PittardParkin2010, Lamberts2012, PittardDawson2018}. Existing approaches synthesize the emission assuming collisional ionization equilibrium (CIE) on 3D grids \citep[e.g.,][]{Pittard2009, PittardParkin2010}, account for non-equilibrium ionization (NEI) along streamlines in 2D adiabatic models \citep{Zhekov2007}, or use radiative transfer through 3D smoothed-particle hydrodynamics models \citep{Russell2016}. However, these approaches do not explicitly recover the emission from cooling layers that are unresolved by the hydrodynamic simulations. These layers lie behind each of the two shocks bounding the WCR: there, the shocked plasma radiates its thermal energy and cools from the post-shock temperature to $\sim 10^4$\,K, before accumulating at the contact discontinuity that separates the two winds. Their X-ray-emitting part is thin when the shocks are radiative, as discussed below.

In wide binaries, the shocks are generally adiabatic, and the hot post-shock plasma occupies an extended region that can be adequately resolved by the computational grid. In close systems, particularly those hosting Wolf--Rayet (WR) stars, the dense winds collide closer to the stars and the shocks can become strongly radiative \citep{Stevens1992}. The cooling parameter $\chi = t_{\rm cool}/t_{\rm esc}$, defined as the ratio of the cooling time of the shocked plasma to its escape time from the WCR, is $\lesssim 1$, and the X-ray-emitting part of the cooling layer has a thickness $l_{\rm X}$ that can be comparable to or smaller than the cell size\footnote{For a pre-shock speed of $1000\,\kms$ and a density of $10^{-13}$\,g\,cm$^{-3}$, $l_{\rm X} \approx 0.2\,\Rsun$ for solar composition, whereas 3D simulations of whole binaries typically have cells of 0.1--1\,$\Rsun$.}. When the shocks are strongly radiative, the cooled gas accumulates at the contact discontinuity, and the WCR collapses into a thin, dense shell prone to thin-shell instabilities \citep[e.g.,][]{Vishniac1994}, making its X-ray emission particularly challenging to model. When the cooling layer is spread over only a few cells, its temperature structure is poorly resolved. Numerical diffusion also mixes hot plasma with the cold shell at the contact discontinuity, artificially enhancing cooling in the mixed cells \citep[e.g.,][]{ParkinPittard2010}. As a result, the predicted X-ray luminosity of radiative WCRs can depend strongly on numerical resolution \citep[e.g.,][]{Stevens1992, Kee2014}.

An alternative approach was proposed by \citet{Antokhin2004}, who derived the shock properties from a model of the WCR and computed the emission from each shock using a 1D model of its radiative cooling layer. Here, we present XCAPE (X-ray Colliding-wind Absorbed-Plasma Emission\footnote{\url{https://xcape-code.github.io/}}), a Python code that extends this approach to 3D non-relativistic MHD/HD simulations. Unlike prescriptions based on an analytical description of the WCR, XCAPE identifies shocks directly in the simulated flow and reconstructs the emission from unresolved cooling layers using a steady-state model that accounts for electron--ion temperature disequilibrium and non-equilibrium ionization. This sub-grid emission is then combined with that of the hot plasma resolved by the computational grid. XCAPE also accounts for absorption by integrating the column density along the LoS through the 3D domain for each emitting cell and sub-grid element and applying the corresponding attenuation to its spectrum before folding the total emission through the instrument response. The code builds on methods developed to synthesize X-ray emission from supernova remnants and novae \citep[e.g.,][]{Orlando2009, Orlando2015, Miceli2019, Orlando2024, Orlando2025a, Orlando2025b}, where the shocks are assumed to be resolved, and extends them to colliding winds with unresolved radiative shocks.

XCAPE is designed for simulations performed with the \textsc{pluto} code \citep{Mignone2007, Mignone2012} and can treat both radiative and adiabatic shocks. Although developed for CWBs, its underlying approach can be extended to other systems with unresolved radiative shocks (Sect.~\ref{sect:summary}). In this paper, we describe the method and its approximations, validate its individual components, and assess the uncertainties in the resulting synthetic observables. We apply XCAPE to 3D HD models of two O+O binaries with partially radiative and adiabatic shocks, respectively. Their parameters are taken from the cwb1 and cwb2 models of \citet{Pittard2009} and \citet{PittardParkin2010}, providing independent benchmarks for comparison with previous calculations.

The paper is organized as follows. Section~\ref{sect:models} describes the HD models and the two test systems. Section~\ref{sect:xcape} presents XCAPE, including the synthesis and absorption of grid-resolved emission, the sub-grid treatment of unresolved radiative shocks, validation tests, limitations, and the computation of synthetic observables. Section~\ref{sect:tests} presents the X-ray emission of the test models and assesses its uncertainties. Section~\ref{sect:tests_accuracy} discusses the capabilities of XCAPE and provides recommendations for its use. Finally, Sect.~\ref{sect:summary} summarizes our findings and discusses the applicability of XCAPE to other systems.

\section{Test cases: 3D hydrodynamic models of two O+O colliding-wind binaries}
\label{sect:models}

The test models are two O6V+O6V binaries (Sect.~\ref{sect:model_tests}). The stars orbit counterclockwise on a circular orbit of separation $a$ and period $P_{\rm orb}$ about the $z$ axis. In the corotating frame, they remain at rest at distances $a_1 = a\,M_2/(M_1+M_2)$ and $a_2 = a\,M_1/(M_1+M_2)$ from the center of mass ($M_1$ and $M_2$ being the stellar masses), along the line joining their centers, which forms an angle $\phi_0$ with the $x$ axis. Each star is represented by a sphere of radius $R_*$, within which the wind boundary conditions are imposed:
\begin{equation}
\rho = \frac{\dot{M}}{4\pi r_i^2 v_0}~, \qquad
\vec{u} = v_0\,\hat{\vec{n}}_i~,
\label{eq:wind}
\end{equation}
where $\dot{M}$ is the mass-loss rate, $r_i$ the distance from the center of star~$i$, $\hat{\vec{n}}_i$ the radial unit vector, and $v_0$ the launching speed; in the inertial frame, this corresponds to $v_0\,\hat{\vec{n}}_i + \vec{\Omega}\times\vec{r}$ (synchronous rotation). The injected wind is assigned an initial temperature equal to the stellar effective temperature.

The physical model includes wind acceleration, radiative inhibition and braking by the companion, orbital motion, radiative cooling, and electron--ion temperature disequilibrium. We solve the equations of mass, momentum, and energy conservation for an ideal, fully ionized gas in the corotating frame, including the gravitational and radiative forces of both stars, the inertial forces, and optically thin radiative losses:
\begin{equation}
\begin{array}{l}
\displaystyle \frac{\partial \rho}{\partial t} + \nabla\cdot(\rho\vec{u}) = 0~, \\ \\
\displaystyle \frac{\partial (\rho\vec{u})}{\partial t} + \nabla\cdot(\rho\vec{u}\vec{u}) + \nabla p = \rho\,\vec{g}~, \\ \\
\displaystyle \frac{\partial E}{\partial t} + \nabla\cdot[(E+p)\vec{u}] = \rho\,\vec{u}\cdot\vec{g} - n_{\rm e}n_{\rm H}\Lambda(T_{\rm e})~,
\end{array}
\label{eq:hd}
\end{equation}
where $\rho$ is the mass density, $\vec{u}$ the velocity in the corotating frame, $p$ the thermal pressure, $E = p/(\gamma-1) + \rho u^2/2$ the total energy density, $\gamma = 5/3$ the adiabatic index, $n_{\rm e}$ and $n_{\rm H}$ the electron and hydrogen number densities, and $\Lambda(T_{\rm e})$ the cooling function evaluated at the electron temperature $T_{\rm e}$. The acceleration
\begin{equation}
\vec{g} = \sum_{i=1,2}\left(\vec{g}_{{\rm grav},i} + \vec{g}_{{\rm rad},i}\right)
- 2\,\vec{\Omega}\times\vec{u} - \vec{\Omega}\times(\vec{\Omega}\times\vec{r})
\label{eq:gtot}
\end{equation}
includes the gravitational and radiative accelerations of the two stars (Sect.~\ref{sect:model_radforce}) and the Coriolis and centrifugal accelerations, where $\vec{\Omega}$ is the orbital angular velocity and $\vec{r}$ the position relative to the center of mass. 

We also advect passive tracers $C_k$ that satisfy

\begin{equation}
\frac{\partial (\rho C_k)}{\partial t} + \nabla\cdot(\rho C_k\vec{u}) = 0~.
\end{equation}

\noindent
The tracer $C_1$ distinguishes the material originating from the two stars ($C_1=1$ for star~1 and $C_1=0$ for star~2). Two additional tracers record the electron entropy, used to reconstruct $T_{\rm e}$, and the ionization time. A non-advected flag identifies computational cells inside the stars, which are used to account for stellar occultation in the X-ray synthesis. 

All simulations were performed with the \textsc{pluto} code, a modular Godunov-type framework for astrophysical fluid dynamics \citep{Mignone2007, Mignone2012}. The numerical setup, gravitational and radiative forces, treatment of electron heating and ionization time, and radiative cooling function are described in Appendices~\ref{app:numerics}--\ref{app:cooling}.

\subsection{Gravity and radiative forces}
\label{sect:model_radforce}

In close binaries, the winds may collide before reaching their terminal velocities. The radiation field of each star reduces the acceleration of the companion's wind (radiative inhibition; \citealt{Stevens1994}) and can further decelerate it near the shock (radiative braking; \citealt{Gayley1997}), lowering the pre-shock velocities and, consequently, the post-shock temperatures. Accordingly, the acceleration in Eq.~\ref{eq:gtot} includes the softened gravitational acceleration of both stars, the wind-driving force prescribed to reproduce a $\beta$-law velocity profile for an isolated wind (Eq.~\ref{eq:betalaw}), and the line force exerted by each star on the companion's wind. The latter is evaluated in the Sobolev approximation using effective parameters from the Castor, Abbott, and Klein (CAK) line-driving formalism \citep{Castor1975}, calibrated to reproduce the acceleration of the star's own wind. It is applied only to gas moving towards the irradiating star, thereby accounting for radiative inhibition and braking, and is scaled by a factor $f_{\rm br}$ ($=1$ in the present models). Line driving is switched off in the hot shocked plasma. The formulation is described in Appendix~\ref{app:forces}.

\begin{table}
\caption{Parameters of the 3D test models.}
\label{tab:testpar}
\centering
\small
\setlength{\tabcolsep}{3pt}
\begin{tabular}{lcc}
\hline\hline
 & CWB1 & CWB2 \\
\hline
Regime     &   partially radiative &   adiabatic \\
$M_*$ ($\Msun$), $R_*$ ($\Rsun$) & 30, 10 & 30, 10 \\
$L_*$ ($L_\odot$) & $1.88\times10^5$ & $1.88\times10^5$ \\
$T_{\rm eff}$ (K) & 38\,000 & 38\,000 \\
$\dot{M}$ ($\Msunyr$) & $2\times10^{-7}$ & $2\times10^{-7}$ \\
$v_\infty$ ($\kms$) & 2500 & 2500 \\
$v_0/v_\infty$, $\beta$ & 0.05, 1 & 0.05, 1 \\
$k$, $\alpha$ & 0.054, 0.653 & 0.054, 0.653 \\
$\mathcal{M}_{\rm max}$, $f_{\rm br}$ & 2000, 1 & 2000, 1 \\
$X$, $Y$ & 0.70, 0.28 & 0.70, 0.28 \\
$P_{\rm orb}$ (d), $a$ ($\Rsun$) & 3, 34.3 & 10, 76.6 \\
$\Delta x$ ($\Rsun$) & 1, 0.5, 0.25 & 1.25 \\
Uniform region ($\Rsun$) & $|x|,|y| < 28$, $|z| < 12.5$ & $|x|,|y| < 55$, $|z| < 20$ \\
Domain ($\Rsun$) & $\pm120$ & $\pm285$ \\
Cells ($\Delta x = 0.5$, 1.25) & $232^2\times178$ & $216^2\times152$ \\
Pre-shock speed ($\kms$) & 740--790 (730) & 1610 (1630) \\
$\chi$ & 0.2 & 9 \\
\hline
\end{tabular}
\tablefoot{Both stars have the same parameters: mass $M_*$, radius $R_*$, luminosity $L_*$, effective temperature $T_{\rm eff}$, mass-loss rate $\dot{M}$, terminal velocity $v_\infty$, launching speed $v_0$, and velocity-law exponent $\beta$ (Eq.~\ref{eq:betalaw}); $k$, $\alpha$, and $\mathcal{M}_{\rm max}$ are the effective CAK parameters and the maximum force multiplier, and $f_{\rm br}$ scales the line force of the companion (Appendix~\ref{app:forces}); $X$ and $Y$ are the H and He mass fractions. $\Delta x$ is the cell size in the uniform region of the grid (Appendix~\ref{app:numerics} and Fig.~\ref{fig:grid}). The pre-shock speed is measured on the line of centers; in parentheses, the values of \citet{PittardParkin2010}. $\chi$ is computed with $d_{12}$ equal to the distance from the star to the contact discontinuity \citep{Stevens1992}; with the separation, as in \citet{PittardParkin2010}, it is 0.4 and 18 (0.34 and 19 in their models).}
\end{table}

\subsection{Test models}
\label{sect:model_tests}

The two test models adopted here consist of identical stars and winds on circular orbits with periods of 3\,d (CWB1) and 10\,d (CWB2) (Table~\ref{tab:testpar}). Using the pre-shock velocities along the line of centers (see below), the cooling parameter of \citet{Stevens1992},
$\chi \approx v_8^4 d_{12}/\dot{M}_{-7}$,
where $v_8$ is the pre-shock velocity in units of $10^8$\,cm\,s$^{-1}$, $d_{12}$ is the distance from the star to the contact discontinuity in units of $10^{12}$\,cm, and $\dot{M}_{-7}$ is the mass-loss rate in units of $10^{-7}\,\Msunyr$, is approximately 0.2 for CWB1 and 9 for CWB2. The shocks are therefore partially radiative ($\chi < 1$) in CWB1 and adiabatic ($\chi \gg 1$) in CWB2. The two models thus sample distinct radiative regimes of the WCR and provide complementary tests of XCAPE.

For CWB1, we performed three runs with cell sizes of 1, 0.5, and $0.25\,\Rsun$ in the WCR region (CWB1-LR, CWB1, and CWB1-HR, respectively). The nominal cell sizes near the WCR in CWB1 and CWB2 are those of the uniform grids used by \citet{Pittard2009}: 0.5 and $1.25\,\Rsun$, respectively. The models were evolved for 1.5 (CWB1) and 1.25 (CWB2) orbital periods, and we analyzed snapshots at $t \approx 1.2\,P_{\rm orb}$ (CWB1) and $1.0\,P_{\rm orb}$ (CWB2), after the WCR had reached a quasi-stationary state in the corotating frame.

\begin{figure}
\centering
\includegraphics[width=\columnwidth]{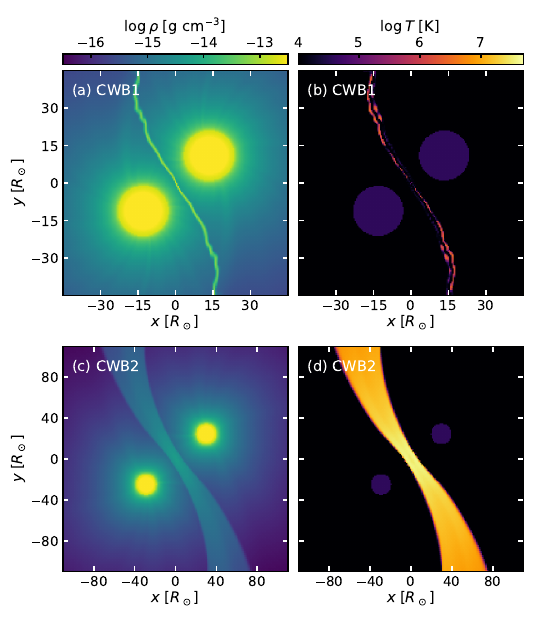}
\caption{Density (left) and temperature (right) in the orbital plane of the test models CWB1 (partially radiative; top, $\Delta x = 0.5\,\Rsun$) and CWB2 (adiabatic; bottom) in the corotating frame, after 1.2 and 1.0 orbits, respectively. The panels show a zoom on the central region, $|x|, |y| \leq 45\,\Rsun$ for CWB1 and $\leq 110\,\Rsun$ for CWB2, of computational domains extending over $\pm120\,\Rsun$ and $\pm285\,\Rsun$ (Table~\ref{tab:testpar}). Note the different spatial scales.}
\label{fig:models}
\end{figure}

Figure~\ref{fig:models} shows the two models, zooming in on the region close to the binary systems. In both, the winds collide approximately midway between the stars, and the WCR is bent by the Coriolis force. Along the line of centers, radiative inhibition and braking reduce the pre-shock velocities to $740$--$790\,\kms$ in CWB1 and $\approx 1610\,\kms$ in CWB2. These values are close to those of \citet{PittardParkin2010} (Table~\ref{tab:testpar}), whose winds are driven by the combined CAK line force of both stars \citep{Pittard2009}. In CWB2, the shocked plasma forms a thick layer with temperatures of $(3$--$3.7)\times10^7$\,K, an emission measure ${\rm EM}(T > 10^7\,{\rm K}) \approx 7.8\times10^{55}$\,cm$^{-3}$, and a maximum temperature of $3.8\times10^7$\,K, where ${\rm EM} = \int n_{\rm e}n_{\rm H}\,{\rm d}V$ is integrated over the plasma above the specified temperature. In CWB1, the plasma near the apex cools within a few cells, forming a thin shell with $\rho \approx 10^{-14}$\,g\,cm$^{-3}$. Hot plasma remains on the grid mainly in the WCR wings, where the shocks are oblique, reducing the normal pre-shock velocity, and the density is lower, lengthening the cooling time. These regions remain partially radiative, with ${\rm EM}(T > 10^6\,{\rm K}) \approx (2.3$--$2.7)\times10^{55}$\,cm$^{-3}$, ${\rm EM}(T > 10^7\,{\rm K}) \approx (2$--$4)\times10^{53}$\,cm$^{-3}$, and maximum temperatures of $1.1$--$1.2\times10^7$\,K.

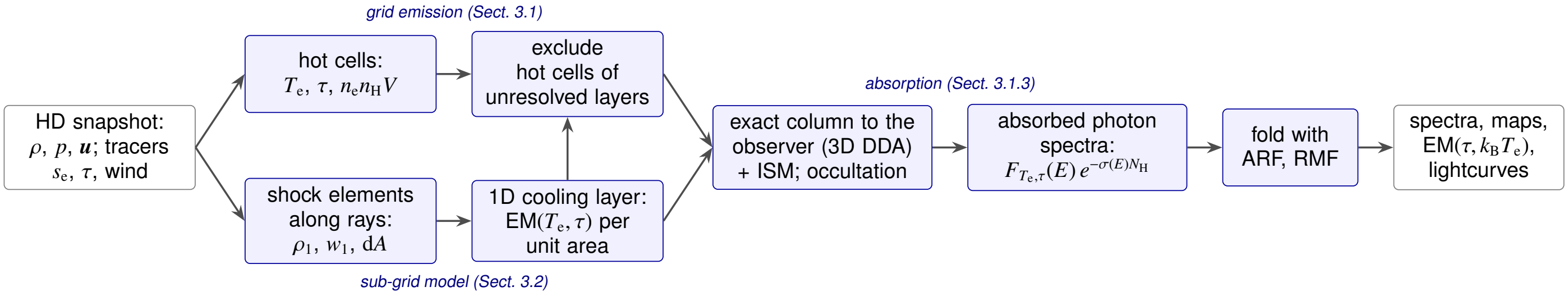
\begin{figure*}
\centering
\resizebox{\textwidth}{!}{%
\begin{tikzpicture}[
  box/.style={draw=blue!60!black,fill=blue!6,rounded corners=2pt,align=center,font=\sffamily\footnotesize,minimum height=11mm,text width=25mm},
  dat/.style={draw=black!50,fill=white,rounded corners=2pt,align=center,font=\sffamily\footnotesize,minimum height=11mm,text width=25mm},
  arr/.style={-{Stealth[length=2.2mm]},black!70,thick},
  lab/.style={font=\sffamily\scriptsize\itshape,text=blue!50!black}]
\node[dat] (pluto) {HD snapshot:\\ $\rho$, $p$, $\vec{u}$; tracers\\ $s_{\rm e}$, $\tau$, wind};
\node[box,anchor=west] (grid) at ($(pluto.east)+(7mm,10.5mm)$) {hot cells:\\ $T_{\rm e}$, $\tau$, $n_{\rm e}n_{\rm H}V$};
\node[box,anchor=west] (rays) at ($(pluto.east)+(7mm,-10.5mm)$) {shock elements\\ along rays:\\ $\rho_1$, $w_1$, ${\rm d}A$};
\node[box,right=5mm of grid] (excl) {exclude hot cells of\\ unresolved layers};
\node[box,right=5mm of rays] (layer) {1D cooling layer:\\ EM$(T_{\rm e},\tau)$ per\\ unit area};
\node[box,anchor=west,text width=29mm] (col) at ($(excl.east)!0.5!(layer.east)+(7mm,0)$) {exact column to the\\ observer (3D DDA)\\ + ISM; occultation};
\node[box,right=5mm of col,text width=29mm] (abs) {absorbed photon\\ spectra:\\ $F_{T_{\rm e},\tau}(E)\,e^{-\sigma(E)N_{\rm H}}$};
\node[box,right=5mm of abs,text width=17mm] (fold) {fold with\\ ARF, RMF};
\node[dat,right=5mm of fold,text width=22mm] (out) {spectra, maps,\\ EM$(\tau,k_{\rm B}T_{\rm e})$,\\ lightcurves};
\node[lab,above=0.5mm of $(grid.north)!0.5!(excl.north)$] {grid emission (Sect.~\ref{sect:grid})};
\node[lab,below=0.5mm of $(rays.south)!0.5!(layer.south)$] {sub-grid model (Sect.~\ref{sect:subgrid})};
\node[lab,above=0.5mm of $(col.north)!0.5!(abs.north)$] {absorption (Sect.~\ref{sect:absorption})};
\draw[arr] (pluto.east) -- (grid.west); \draw[arr] (pluto.east) -- (rays.west);
\draw[arr] (grid) -- (excl); \draw[arr] (rays) -- (layer); \draw[arr] (layer) -- (excl);
\draw[arr] (excl.east) -- (col.west); \draw[arr] (layer.east) -- (col.west);
\draw[arr] (col) -- (abs); \draw[arr] (abs) -- (fold); \draw[arr] (fold) -- (out);
\end{tikzpicture}}
\caption{Flowchart of the synthesis of one snapshot with XCAPE. Upper branch: emission of the plasma resolved by the grid (Sect.~\ref{sect:grid}); lower branch: sub-grid model of the unresolved radiative shocks (Sect.~\ref{sect:subgrid}). The absorption (Sect.~\ref{sect:absorption}) is applied to each emitting element before folding through the instrument response. Symbols: $s_{\rm e}$ electron entropy, $\tau$ ionization time, $T_{\rm e}$ electron temperature, $V$ cell volume, $\rho_1$ and $w_1$ upstream density and normal velocity of the shock, ${\rm d}A$ area of the shock element, $F_{T_{\rm e},\tau}(E)$ photon spectrum, $\sigma(E)$ photoabsorption cross section, $N_{\rm H}$ column density; DDA: digital differential analyzer; ISM: interstellar medium; ARF and RMF: ancillary response file (effective area) and redistribution matrix file.}
\label{fig:pipeline}
\end{figure*}

\section{XCAPE: Synthesis of the thermal X-ray emission}
\label{sect:xcape}

XCAPE post-processes snapshots from 3D MHD/HD simulations, such as those described in Sect.~\ref{sect:models}, performed either in the inertial frame or in a frame corotating with the binary. It uses passive tracers to reconstruct the electron temperature, ionization time, and wind origin\footnote{Future versions will also accept simulations without these tracers, assuming $T_{\rm e}=T$ and CIE and treating the two winds as a single component.}. The X-ray emission from each snapshot is computed as the sum of two contributions (Fig.~\ref{fig:pipeline}): (i) emission from hot plasma resolved by the grid, evaluated cell by cell; and (ii) emission from unresolved radiative shocks, reconstructed through a sub-grid model of their cooling layers. To avoid double-counting, plasma represented by the sub-grid component is excluded from the grid-resolved contribution. Each emitting cell and sub-grid element is assigned its own LoS absorbing column, and the resulting absorbed spectra are accumulated and folded through the instrumental response. XCAPE produces synthetic spectra, images, EM distributions, and lightcurves.

\subsection{Emission of the plasma resolved by the grid}
\label{sect:grid}

The emission from each grid cell is computed from its electron temperature, ionization time, and EM (Sect.~\ref{sect:grid_em}), using spectral tables for the composition adopted in the HD model (Sect.~\ref{sect:grid_tables}). The resulting spectrum is attenuated along the LoS to the observer (Sect.~\ref{sect:absorption}). The same spectral tables and absorption treatment are used for the sub-grid emission described in Sect.~\ref{sect:subgrid}.

\subsubsection{Electron temperature, ionization time, and EM}
\label{sect:grid_em}

From the tracers of the HD model (Appendix~\ref{app:electrons}), XCAPE reconstructs the electron entropy $s_{\rm e} = p_{\rm e}/\rho^\gamma$ ($p_{\rm e}$ being the electron pressure) and the ionization time $\tau = \int n_{\rm e}\,{\rm d}t$, and derives the electron temperature
\begin{equation}
T_{\rm e} = T\,\min\left(1, \frac{s_{\rm e}\,\rho^{\gamma}}{f_{\rm e}\,p}\right)~, \qquad f_{\rm e} = \frac{Z_{\rm eff}}{1+Z_{\rm eff}}~,
\label{eq:te}
\end{equation}
and the ion temperature $T_{\rm i} = (1+Z_{\rm eff})\,T - Z_{\rm eff}\,T_{\rm e}$, where $T = \mu m_{\rm u}p/k_{\rm B}\rho$ is the mean temperature, $\mu$ the mean molecular weight, $m_{\rm u}$ the atomic mass unit, $k_{\rm B}$ the Boltzmann constant, and $Z_{\rm eff} = n_{\rm e}/n_{\rm i}$ the mean ion charge ($n_{\rm i}$ being the ion density). Since the outputs of the simulation store $s_{\rm e}$ before the Coulomb exchange of the last time step, XCAPE applies the same analytic relaxation over that step.

A cell emits if it lies outside the stars, its mean temperature $T$ exceeds $10^6$\,K, $n_{\rm e} > 10^8$\,cm$^{-3}$, and its projection on the sky falls within the field of view\footnote{These thresholds exclude gas that contributes less than 0.1\% (CWB1) and 2\% (CWB2) of the [0.5, 8]\,keV count rate in the test models; they can be changed in the code.}. For a fully ionized plasma with H and He mass fractions $X$ and $Y$, and metallicity $Z = 1-X-Y$,
\begin{equation}
n_{\rm H} = \frac{X\rho}{1.008\,m_{\rm u}}~, \qquad n_{\rm e} = \frac{\rho}{m_{\rm u}}\left(\frac{X}{1.008} + \frac{2Y}{4.0026} + \frac{Z}{2}\right)~,
\label{eq:nenh}
\end{equation}
and each cell contributes the emission measure ${\rm EM} = n_{\rm e}n_{\rm H}V$, with $V$ the exact volume of the (possibly stretched) cell. The tracer $C_1$ is used to partition the EM between the two winds, allowing their contributions to be tracked separately.

\subsubsection{Spectral tables}
\label{sect:grid_tables}

For this paper, the plasma emission is computed using the NEI model VNEI \citep{Borkowski2001} in XSPEC \citep{Arnaud1996}, with atomic data from ATOMDB \citep{Smith2001, Foster2020}. Spectra are tabulated for unit normalization, $10^{-14}\,{\rm EM}/(4\pi D^2)=1$, where $D$ is the distance, on a logarithmically spaced grid of 60 electron temperatures between $1.16\times10^6$ and $1.16\times10^8$\,K (0.1--10\,keV) and 60 values of $\tau$ between $10^8$ and $10^{13}$\,s\,cm$^{-3}$. XCAPE uses the nearest table entry, corresponding to maximum offsets of $\approx4\%$ in $T_{\rm e}$ and $\approx10\%$ in $\tau$ (spacings of 8\% and 22\%).

Compared with bilinear interpolation in $(\log T_{\rm e},\log\tau)$, this approach changes the [0.5, 2] and [2, 8]\,keV counts of plasma at a single $(T_{\rm e},\tau)$ by median values of 2 and 5\%, respectively, reaching 9 and 22\% at the 95th percentile. These differences are evaluated for $T_{\rm e}=2\times10^6$--$3\times10^7$\,K and $\tau=10^{10}$--$10^{13}$\,s\,cm$^{-3}$. The count rate of the \ion{Fe}{xxv} line differs by 14\%. For the EM distributions tested, which span several table entries as typically occurs in CWBs, these differences largely average out, yielding discrepancies below 0.4\% in the resulting band and line counts. Plasma with $\tau>10^{13}$\,s\,cm$^{-3}$, effectively in CIE, is assigned to the last entry in the $\tau$ dimension of the tables.

The tables distributed with XCAPE use the solar abundances of \citet{Anders1989} and \citet{Wilms2000}; alternative abundance sets can be accommodated by generating new tables with the provided tools. The abundances adopted in the tables must be consistent with the composition of the HD model, both for the EM normalization through $X$ and $Y$ in Eq.~\ref{eq:nenh} and for the cooling function (Appendix~\ref{app:cooling}). Resonant scattering, charge exchange, and non-thermal emission are not included. XCAPE also accepts user-supplied spectral tables.

\subsubsection{Absorption and occultation}
\label{sect:absorption}

For each emitting cell and sub-grid element, XCAPE computes the LoS column density through the 3D grid using a vectorized 3D digital differential analyzer \citep[DDA;][]{AmanatidesWoo1987}. The ray starts at the center of the emitting cell and is followed toward the observer through all the cells it crosses; the local column is $N_{\rm H,loc} = \sum n_{\rm H}\,\Delta s$, where $\Delta s$ is the length of the ray segment within each cell. For the emitting cell itself, only the segment from its center to its boundary is counted, that is, the emission is assumed to originate at the cell center. Rays intersecting a stellar cell, identified through a flag written by the simulation, are occulted. The interstellar column $N_{\rm H,ISM}$ is then added.

In CWBs, local columns are large and vary by orders of magnitude among emitting elements. Since the redistribution matrix (RMF) mixes photons across energies with different absorption, spectra absorbed and folded through the instrumental response cannot be interpolated in $N_{\rm H}$. XCAPE therefore applies absorption to the photon spectra before folding. The count spectrum of an element with emission measure EM is
\begin{eqnarray}
S({\rm ch}) & = & \frac{10^{-14}\,{\rm EM}}{4\pi D^2} \sum_E F_{T_{\rm e},\tau}(E)\,A(E)\,R(E,{\rm ch}) \nonumber \\
 & & \times \exp\Big[-\sigma_{\rm ISM}N_{\rm H,ISM} - \sigma_{\rm loc}\sum\nolimits_j \mathcal{R}_j N_{{\rm H,loc},j}\Big]~,
\label{eq:counts}
\end{eqnarray}
where $F_{T_{\rm e},\tau}(E)$ is the unabsorbed photon spectrum for unit normalization, $A(E)$ the effective area (ARF), and $R(E,{\rm ch})$ the RMF, with ${\rm ch}$ the detector channel. The energy-dependent cross sections per H atom, $\sigma_{\rm ISM}$ and $\sigma_{\rm loc}$, describe the neutral interstellar and local absorbers, respectively. The factor $\mathcal{R}_j$ accounts for the reduction of the local cross section due to ionization in temperature bin $j$, which contains column $N_{{\rm H,loc},j}$ (see below). The absorbed photon spectra from all emitting elements are accumulated and folded through the instrumental response only once, making the computational cost of response folding independent of the number of emitting elements. Photon spectra are reconstructed from the folded XSPEC tables, and the cross sections are calibrated against the absorbed tables (Appendix~\ref{app:photon}).

As the plasma ionization increases, its photoelectric opacity per hydrogen nucleus decreases, particularly above $\sim10^6$\,K. For the adopted composition, the opacity becomes very small above a few $10^6$\,K, whereas assuming neutral material would overestimate attenuation along LoSs crossing the hot WCR. XCAPE therefore scales the local cross section by
\begin{equation}
\mathcal{R}(E, T_{\rm e}) = \frac{\sum_Z A_Z \sum_i f_{Z,i}(T_{\rm e})\,\sigma_{Z,i}(E)}{\sum_Z A_Z\,\sigma_{Z,1}(E)}~,
\label{eq:rion}
\end{equation}
where $A_Z$ are elemental abundances, $f_{Z,i}$ the CIE ion fractions at electron temperature $T_{\rm e}$ from CHIANTI~10.1 \citep{Dere2009, Dere2023}, and $\sigma_{Z,i}$ the ground-state photoionization cross sections summed over subshells \citep{Verner1995, Verner1996}; $i=1$ denotes the neutral atom. Using the ratio $\mathcal{R}$ rather than its numerator alone preserves the calibration of the neutral cross section: the neutral cross section of \citet{Verner1996} agrees with that in the tables to within 1.4\% above 0.7\,keV (95\% of energy bins), except near absorption edges. At 1\,keV, for example, $\mathcal{R}=0.59$, 0.11, and $4\times10^{-3}$ at $10^6$, $3\times10^6$, and $10^7$\,K, respectively. Gas below $10^{4.5}$\,K is treated as neutral. During the same DDA traversal, each element's column is accumulated in $\log T_{\rm e}$ bins of 0.1\,dex from $10^{4.5}$ to $10^8$\,K, using the bin-averaged $\mathcal{R}_j(E)$ in Eq.~\ref{eq:counts}. Absorption validation is summarized in Table~\ref{tab:tests} and Appendix~\ref{app:photon}.

The absorber ionization is calculated in CIE at the local electron temperature. The model neglects both underionization in recently shocked gas (NEI), which increases opacity, and photoionization of the winds by the stellar radiation and by the X-ray and extreme-ultraviolet (EUV) radiation of the WCR, which decreases it. Reconstructed photon tables are accurate to 1--3\%. Wind columns beyond the computational domain are also omitted. For CWB1 (domain of $\pm120\,\Rsun$), this contribution is $\approx(2$--$4)\times10^{20}$\,cm$^{-2}$ from the corners to the faces of the domain, i.e., 20--40\% of the adopted interstellar column (Sect.~\ref{sect:tests}), and reduces the [0.5, 10]\,keV luminosity by 5--8\% (2--4\% for CWB2, whose domain is larger); it can be added analytically. Thus, XCAPE accurately accounts for absorption by the column within the computational domain, but does not provide a self-consistent treatment of wind ionization.

\subsection{Emission of the unresolved radiative shocks: sub-grid model}
\label{sect:subgrid}

Behind a radiative shock, the plasma cools from the post-shock temperature
\begin{equation}
T_{\rm s} = \frac{3}{16}\,\frac{\mu m_{\rm u}}{k_{\rm B}}\,w_1^2 \approx 1.4\times10^{7}\,{\rm K}\left(\frac{w_1}{1000\,\kms}\right)^2
\label{eq:ts}
\end{equation}
($\mu = 0.62$ for the test models; $w_1$ is the speed of the upstream gas normal to the shock, in the frame of the shock) to $\sim 10^6$\,K over a length $l_{\rm X}$, defined as the distance at which $T_{\rm e}$ drops below $10^6$\,K. It scales as the inverse of the upstream density $\rho_1$ and increases steeply with $w_1$ (see Sect.~\ref{sect:intro} for a typical value). The grid cannot describe this emission unless it resolves $l_{\rm X}$ with hundreds of cells (Sect.~\ref{sect:subgrid_tests}). This motivates a sub-grid treatment of the cooling layer. Following \citet{Antokhin2004}, XCAPE derives the properties of the shocks from the 3D model (Sect.~\ref{sect:subgrid_elements}) and describes the cooling layers with a 1D steady model (Sect.~\ref{sect:subgrid_layer}).

\subsubsection{Steady model of the cooling layer}
\label{sect:subgrid_layer}

The layer is a steady, planar flow in the frame of the shock. The upstream gas (density $\rho_1$, normal speed $w_1$) is cold, and the Rankine--Hugoniot conditions give $\rho_2 = 4\rho_1$, $v_2 = w_1/4$, and $p_2 = (3/4)\rho_1w_1^2$ immediately behind the shock. With the mass and momentum fluxes $j = \rho v = \rho_1w_1$ and $\Pi = p + jv = \rho_1w_1^2$, where $v$ is the flow speed relative to the shock, the energy equation gives
\begin{equation}
\frac{{\rm d}v}{{\rm d}t} = -\frac{v\,\mathcal{L}}{(5/2)\Pi - 4jv}~,
\label{eq:layer_v}
\end{equation}
where $t$ is the time after the shock (${\rm d}x = v\,{\rm d}t$) and $\mathcal{L} = n_{\rm e}n_{\rm H}\Lambda(T_{\rm e})$ are the radiative losses per unit volume, computed with the cooling function of the HD model (Appendix~\ref{app:cooling}). These relations assume a strong shock in an ideal monatomic gas ($\gamma=5/3$). The electron pressure follows
\begin{equation}
\frac{3}{2}\,\frac{{\rm d}(p_{\rm e}\mathcal{V})}{{\rm d}t} = -p_{\rm e}\,\frac{{\rm d}\mathcal{V}}{{\rm d}t} + \mathcal{V}\left[\frac{3}{2}\,n_{\rm e}k_{\rm B}\nu_{\rm ei}(T_{\rm i} - T_{\rm e}) - \mathcal{L}\right]~,
\label{eq:layer_pe}
\end{equation}
with $\mathcal{V} = 1/\rho$ the specific volume and the electron--ion collision frequency $\nu_{\rm ei}$ and Coulomb logarithm as in the HD model (Appendix~\ref{app:electrons}). At the shock, the electrons are heated as in the HD model. We integrated Eqs.~\ref{eq:layer_v} and \ref{eq:layer_pe}, together with $\tau$ (for $T_{\rm e} > 10^6$\,K) and the EM per unit area, ${\rm d\,EM} = n_{\rm e}n_{\rm H}\,{\rm d}x$, down to $5\times10^5$\,K, and binned the EM on the $(T_{\rm e}, \tau)$ grid of the spectral tables. Figure~\ref{fig:tests1d}a shows an example. For $w_1 = 1000\,\kms$, electrons and ions approach thermal equilibrium within $\approx0.2\%$ of the cooling time ($\approx0.3\%$ of $l_{\rm X}$) (Appendix~\ref{app:electrons}). $\tau$ reaches $3\times10^{14}$\,s\,cm$^{-3}$ at $l_{\rm X}$, so that most of the EM of the layer is in CIE, and the layer radiates 97\% of $\rho_1w_1^3/2$ down to $5\times10^5$\,K.

For a given $w_1$, the layer is self-similar in $\rho_1$ (the radiative rates scale as $\rho^2$ and the Coulomb exchange as $\rho$, apart from the Coulomb logarithm): $T_{\rm e}$, $T_{\rm i}$, and $\tau$ depend on $\rho_1t$, the lengths scale as $\rho_1^{-1}$, and the EM per unit area as $\rho_1$. XCAPE therefore computes the layers for 48 values of $w_1$ between 300 and $4000\,\kms$ at the reference density $\rho_{\rm ref} = 10^{-13}$\,g\,cm$^{-3}$, stores them, and rescales them to each shock. Shocks with $T_{\rm s} \lesssim 1.3\times10^6$\,K contribute negligibly to the [0.5, 8]\,keV band.

The steady model assumes that the plasma cools before leaving the WCR. To account approximately for the escape of the hot plasma along the WCR when the shocks are partially radiative, each layer is truncated at the time after the shock crossing
\begin{equation}
t_{\rm esc} = f_{\rm esc}\,\frac{d}{c_{\rm s,2}}~,
\label{eq:tesc}
\end{equation}
that is, at the distance $x(t_{\rm esc})$ downstream of the shock along its normal, where $d$ is the distance of the shock from its star, $c_{\rm s,2} = (5/16)^{1/2}w_1$ the post-shock sound speed, and $f_{\rm esc}$ a factor of order unity ($f_{\rm esc} = 1$ by default). For this purpose, the EM distributions are tabulated also vs $\theta = t/t_{\rm cool}$ (49 values in $10^{-3}$--$10^{3}$, linear interpolation in $\theta$), with $t_{\rm cool} = (3/2)\,p_2/\mathcal{L}_2$ ($\mathcal{L}_2$ being the radiative losses immediately behind the shock). Each layer is thus truncated at $\theta_{\rm esc} = t_{\rm esc}/t_{\rm cool}$ (a local analog of $1/\chi$; Sect.~\ref{sect:intro}), which compares the estimated escape time with the immediate post-shock cooling time: the truncation is negligible for strongly radiative shocks ($\theta_{\rm esc} \gg 1$), but important for partially radiative ones ($\theta_{\rm esc} \sim 1$). The factor $f_{\rm esc}$ can also be used to explore a reduced X-ray yield, for example by mixing (Sect.~\ref{sect:subgrid_limits}).

\subsubsection{Shock elements and hybrid emission}
\label{sect:subgrid_elements}

XCAPE locates the shocks with rays cast from the center of each star \citep{Antokhin2004}: $N_{\rm ray}$ rays per star ($4\times10^4$ by default) on a Fibonacci lattice, sampled by trilinear interpolation with steps of 0.4 times the local cell size $h$. Along each ray, the wind shock is the first point where the density increases by a factor $\geq 2$ within three cells while the radial velocity decreases. The upstream state ($\rho_1$, $\vec{u}_1$) is taken at the last sample before the jump with density within 10\% of the wind, the shock velocity $\vec{u}_{\rm sh}$ is that of the densest sample (the shell) within nine cells downstream, and the normal $\hat{n}$ is the direction of $\nabla\ln p$ at the shell. Each ray defines an element with
\begin{equation}
w_1 = (\vec{u}_1 - \vec{u}_{\rm sh})\cdot\hat{n}~, \;
{\rm d}A = \frac{r_{\rm u}^2\,\Delta\Omega}{\max(|\hat{n}\cdot\hat{r}|,\,0.05)}~, \;
L_{\rm kin} = \frac{1}{2}\rho_1w_1^3\,{\rm d}A~,
\label{eq:element}
\end{equation}
where $r_{\rm u}$ is the distance of the upstream sample from the star, $\hat{r}$ the direction of the ray, and $\Delta\Omega = 4\pi/N_{\rm ray}$. $L_{\rm kin}$ is the kinetic power associated with the velocity component normal to the shock, i.e., the power thermalized at the shock and available to the cooling layer; the tangential component, continuous across the shock, is advected along the WCR and not dissipated. The lower bound of 0.05 in the area correction limits the inferred element area for nearly tangential ray--shock intersections. Each ray carries the mass flux $\dot{M}\Delta\Omega/4\pi$ of its wind once, so that no wind material is counted twice; the total mass flux through the elements, $\sum\rho_1w_1\,{\rm d}A$, compared with the mass-loss rate of the shocked fraction of the wind, is a useful diagnostic of the estimator. Rays with upstream gas hotter than $10^6$\,K or belonging to the other wind are discarded; their plasma is described by the grid. The former include rays crossing resolved shocks: across the numerically smeared jump, the pressure rises before the density, and the sample preceding the density jump is already hot. The rays of each star therefore sample only the shock of its own wind: the two shocks bounding the WCR, each thermalizing the kinetic power of its own wind, are described by distinct sets of elements, and a grid cell downstream of elements of both stars is excluded from the grid emission only once.

The shock velocity is the least robust quantity when the WCR is a thin shell of a few cells. Besides the default estimator, which uses the velocity of the shell, XCAPE offers two alternatives: the shock speed derived from the highest post-shock temperature, $w_1 = (16\,p_2/3\rho_2)^{1/2}$, which requires a resolved hot layer, and a shock at rest in the corotating frame, $\vec{u}_{\rm sh} = 0$, appropriate for a stationary WCR. The spread between the estimators is a measure of the systematic uncertainty of the sub-grid emission (Appendix~\ref{app:valid_energy} and Sect.~\ref{sect:tests_syst}).

An element is unresolved if $l_{\rm X}(w_1, \rho_1) < n_{\rm res}h$, with $n_{\rm res} = 128$ by default (Sect.~\ref{sect:subgrid_tests}). This threshold is a compromise (Appendix~\ref{app:valid_nres}). The EM of an unresolved element is $(\rho_1/\rho_{\rm ref})\,{\rm d}A\,\mathcal{E}_{\rm ref}(T_{\rm e}, \tau; w_1, \theta_{\rm esc})$, where $\mathcal{E}_{\rm ref}$ is the tabulated EM per unit area at $\rho_{\rm ref}$. The hot grid cells downstream of the element over $\max(l_{\rm X}, 2h)$ (at most $n_{\rm res}h$) along $\hat{n}$ are excluded from the grid emission, so that the plasma of the layer is not counted twice. Resolved elements are left to the grid, as are the fast adiabatic shocks near the apex of CWB2, whose rays are discarded by the previous criterion (Appendix~\ref{app:valid_nres}). The spectrum of each element is computed and absorbed as for the grid cells (Sect.~\ref{sect:grid}). The absorbing column is integrated, by default, from the cell of the densest post-shock sample, i.e., from the cold shell; since the cooling layer actually lies between the shock and the contact discontinuity, XCAPE can also start the column from the upstream point of the shock or half way between the two (option \opt{el\_pos}). The difference between these choices measures the uncertainty due to the sub-cell position of the emission (Sect.~\ref{sect:tests_syst}).

\subsubsection{Validation tests}
\label{sect:subgrid_tests}

The sub-grid model and the synthesis are validated with 1D tests and 2D and 3D colliding-wind models (Appendix~\ref{app:valid}, Table~\ref{tab:tests}). The layer reproduces the EM of a time-dependent 1D HD calculation within 1\%, and the ray elements recover the incoming kinetic power within $\approx2\%$, also for moving shocks. Two results motivate the method. First, the grid recovers the EM of the hot plasma behind dynamically formed shocks only if it resolves $l_{\rm X}$ with a few hundred cells, a number that depends on the numerical scheme (Sect.~\ref{sect:tests_lc}). Second, in strongly radiative 2D WCRs the cold shell remains a few cells thick and the grid produces no X-ray emission at any of the tested resolutions, whereas the sub-grid count rate converges within 5\%. No 3D test shows the grid emission approaching the sub-grid estimate as the resolution increases: this would require resolving $l_{\rm X}$ with hundreds of cells in the WCR wings, beyond current 3D capabilities.

\subsubsection{Limitations}
\label{sect:subgrid_limits}

The sub-grid layer is assumed to be steady and planar, requiring the thickness $l_{\rm X}$ of its X-ray-emitting part to be much smaller than the shock curvature radius and the cooling time $t_{\rm cool}$ to be shorter than the variability timescale of the WCR. The model does not account for instabilities in radiative shocks and thin shells \citep{Chevalier1982, Vishniac1994}, thermal conduction, or mixing between hot and cold plasma, all of which can substantially reduce the X-ray emission from radiative shocks \citep{Owocki2013, Kee2014, SteinbergMetzger2018}. Consequently, the sub-grid emission should be regarded as an estimate of the X-ray yield associated with the kinetic power entering unresolved shocks under the adopted assumptions, rather than as a reconstruction of the actual thermal structure of an unstable WCR.

Only the first shock encountered along each ray is treated by the sub-grid model. Plasma in the shell that undergoes subsequent shock crossings is accounted for by the grid only when these structures are spatially resolved. The escape time is approximated as $d/c_{\rm s,2}$, neglecting the acceleration of the shocked flow along the WCR, its geometry, and any further compressions and shock crossings. Accordingly, $f_{\rm esc}$ is a phenomenological parameter and should not be regarded as universal across systems with different geometries and cooling regimes. In the absence of an independent calibration, we vary $t_{\rm esc}$ by a factor of 2 to illustrate its impact (Sect.~\ref{sect:tests_syst}). A more accurate treatment would follow the shocked plasma along the WCR, allowing the HD model itself to constrain $f_{\rm esc}$, for instance through the flow time along the WCR or a tracer recording the time elapsed since shock crossing.

As in the HD model, the sub-grid layer adopts a cooling function computed under CIE, whereas its emission is calculated out of equilibrium. This introduces an inconsistency in the treatment of the cooling and emission. However, for $w_1 \geq 500$\,\kms, less than 1.5\% of the radiated energy and less than 3\% of the X-ray EM of the layers are emitted at $\tau < 10^{12}$\,s\,cm$^{-3}$, whereas the plasma cools to $10^6$\,K only at $\tau \gtrsim 3\times10^{13}$\,s\,cm$^{-3}$. The impact of this inconsistency on the thermal structure is therefore expected to be limited for the models and shock velocities considered here. The uncertainties associated with the escape time, shock velocity, and sub-cell emission position are quantified for the test models in Sect.~\ref{sect:tests_syst}.

XCAPE can also post-process MHD models computed with \textsc{pluto}. The magnetic field does not enter the calculation of the grid-plasma emission or absorption, nor does it affect shock identification, which relies on density, velocity, thermal pressure, and tracers. In the current implementation, however, the sub-grid layer is purely hydrodynamic. A magnetic field tangential to the shock is compressed as the gas cools, causing its pressure to increase relative to the thermal pressure approximately as $(\rho/\rho_1)^2/(1.5\,M_{\rm A}^2)$ in an isobaric layer, where $M_{\rm A}$ is the Alfv\'enic Mach number of the upstream gas normal to the shock. For $w_1 = 1000\,\kms$, this ratio is $\approx 230/M_{\rm A}^2$ at $3\times10^6$\,K and $\approx 2000/M_{\rm A}^2$ at $10^6$\,K. The sub-grid emission from MHD models is therefore expected to be reliable for $M_{\rm A} \gtrsim 50$, for which the magnetic pressure is $\lesssim 10\%$ of the thermal one above $3\times10^6$\,K, in the X-ray-emitting part of the cooling layer (it becomes comparable to it only near $10^6$\,K); since the ratio scales approximately as $w_1^4$ at a given temperature, faster shocks require larger $M_{\rm A}$. For stronger magnetic fields, a magnetized layer model is required; its development and validation are left to future work.

\subsection{Synthetic observables}
\label{sect:outputs}

XCAPE folds the absorbed emission from grid cells and sub-grid elements through the instrument response to generate synthetic observables for comparison with X-ray data. For each snapshot and observer direction, it produces CCD-resolution spectra, count-rate maps in selected energy bands, and diagnostics of the emitting plasma. Lightcurves are obtained by repeating the synthesis at different orbital phases.

Spectra are accumulated separately for the grid and sub-grid components and for the two stellar winds. Doppler shifts and thermal broadening can also be included, although the latter is currently implemented only for the grid component. Both effects are neglected in this work because of their limited impact at CCD resolution. The validation presented here covers CCD spectra, maps, and lightcurves. High-resolution spectra require dedicated validation, as their line profiles depend on the unresolved velocity structure of the cooling layers.

Count-rate maps are constructed by projecting grid-cell emission onto image pixels using a cloud-in-cell scheme. Sub-grid emission is instead distributed over the projected emitting surfaces and layers, while preserving the total count rate. Although the WCR is spatially unresolved in close binaries, these maps help identify the dominant emitting regions and assess the effects of absorption and occultation. XCAPE also stores the EM and absorbed-count distributions in the ($\tau$, $k_{\rm B}T_{\rm e}$) plane, allowing the plasma components contributing to the observed counts to be identified and aiding the interpretation of spectral fits. In addition, the properties of individual shock elements can be output.

The observer's direction is specified by two angles: the inclination $i$ of the LoS relative to the orbital axis ($i = 0\degr$ for pole-on and $90\degr$ for edge-on viewing) and the azimuth $\phi_{\rm obs}$ of the LoS in the orbital plane, measured in the inertial frame. In inertial-frame simulations, orbital phase $\varphi$ is determined by snapshot time, and lightcurves are synthesized from the corresponding time sequence. In unstable WCRs, orbit-to-orbit fluctuations at a given phase may introduce intrinsic variability that is mixed with the orbital modulation.

For simulations performed in the corotating frame, where the WCR is approximately statistically stationary, each snapshot can instead be synthesized at arbitrary orbital phases. This is achieved by rotating the LoS through the grid azimuth $\phi_{\rm obs}+\phi_0-2\pi\varphi$ and transforming velocities to the inertial frame according to $\vec{u}+\vec{\Omega}\times\vec{r}$. Count rates can then be averaged over snapshots at each phase, with their spread providing an estimate of intrinsic variability. Since shock elements and snapshot emission are independent of the observer's direction, they are computed only once and reused for all phases. For CWB1, synthesizing a snapshot at its corresponding orbital phase reproduces the time-ordered synthesis exactly.

On a single core of an Apple M-series workstation running a Linux virtual machine, processing a CWB1 snapshot containing $9.6\times10^6$ cells requires 47\,s and 1.8\,GB of memory, of which 40\,s are spent constructing the shock elements. Each additional orbital phase requires only 6--7\,s. The computational cost of shock-element construction scales with the number of rays, whereas phase synthesis scales with the number of emitting cells.

\section{X-ray emission of the test models}
\label{sect:tests}

We synthesized the X-ray emission of both test models at a distance of 1\,kpc, adopting $N_{\rm H,ISM}=10^{21}$\,cm$^{-2}$, solar abundances from \citet{Anders1989} for both emission and absorption, the ionized local absorber (Sect.~\ref{sect:absorption}), and the \textit{Chandra}/ACIS response. Syntheses were performed for inclinations of $i = 90\degr$ (edge-on) and $0\degr$ (pole-on). Maps and spectra include interstellar absorption. For comparison with \citet{PittardParkin2010}, we report [0.5, 10]\,keV luminosities corrected for interstellar but not circumstellar absorption (hereafter ISM-corrected), together with intrinsic luminosities, which are unabsorbed and unocculted.

Luminosities are estimated from the folded spectra by dividing the counts in each channel by the effective area at the corresponding energy. This approximation neglects RMF redistribution and overestimates the luminosity by $\approx 4\%$, as verified by comparison with the intrinsic spectra. Interstellar absorption is removed channel by channel using a correction calibrated against syntheses with $N_{\rm H,ISM}=0$; after applying a 3\% correction, the residuals are below 1\%. In our phase convention, the stars are in conjunction at $\varphi=0$ and 0.5.

Because the WCR is quasi-stationary in the corotating frame, we synthesized a single snapshot of each model at 12 orbital phases (Sect.~\ref{sect:outputs}), following the approach of \citet{PittardParkin2010} for circular orbits. To assess how representative this snapshot is, we also synthesized eight CWB1 snapshots spanning 0.7 orbits, all at the fixed phase $\varphi=0.17$. Their count rates show an rms dispersion of 2.2\% and deviate by at most 3.5\% from the mean, well below the amplitude of the orbital modulation.

\subsection{Grid and sub-grid emission}
\label{sect:tests_grid}

\begin{figure}
\centering
\includegraphics[width=\columnwidth]{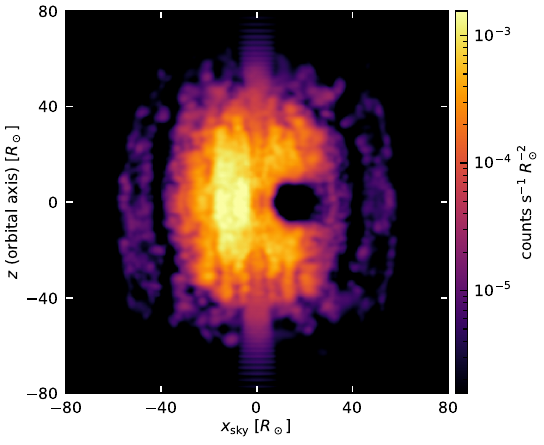}
\caption{Map of the absorbed count rate of CWB1 ($\Delta x = 0.5\,\Rsun$) in [0.5, 8]\,keV at $\varphi = 0.17$ and $i = 90\degr$ (\textit{Chandra}/ACIS, $D = 1$\,kpc, $N_{\rm H,ISM} = 10^{21}$\,cm$^{-2}$). The horizontal axis $x_{\rm sky}$ lies in the orbital plane, while the vertical axis $z$ coincides with the orbital axis; both are centered on the center of mass. The map was computed over the entire domain ($\pm 120\,\Rsun$) and smoothed with a Gaussian of standard deviation $0.75\,\Rsun$ for display. The region shown contains 99.9\% of the total count rate. The dark disk at $x_{\rm sky} \approx +15\,\Rsun$ corresponds to occultation by the star in front of the WCR.}
\label{fig:map}
\end{figure}

\begin{figure}
\centering
\includegraphics[width=\columnwidth]{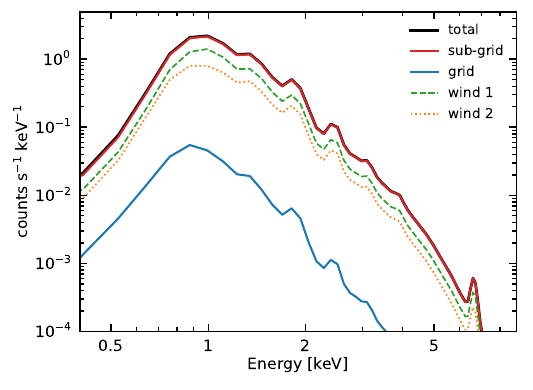}
\caption{Absorbed spectrum of CWB1 for the viewing geometry shown in Fig.~\ref{fig:map}. The total spectrum is shown together with its sub-grid and grid components and the contributions from the two winds. Energy bins are grouped by eight.}
\label{fig:spec}
\end{figure}

Figures~\ref{fig:map} and \ref{fig:spec} show the count-rate map and spectrum of CWB1, respectively. Approximately 98\% of the emission originates from the sub-grid component, i.e., the unresolved cooling layers behind the shocks. The grid-resolved plasma contributes only $\approx 2\%$ and has a substantially softer spectrum. This is because the hottest plasma, located immediately downstream of the shocks, lies within the unresolved portions of the cooling layers and is therefore described by the sub-grid model. The grid consequently retains only cooler, partially resolved plasma.

The emission is concentrated within $|x_{\rm sky}|, |z| \lesssim 40\,\Rsun$ of the center of mass, where 97\% of the map count rate originates. Faint arcs at $|x_{\rm sky}|\approx 50\,\Rsun$ trace the outer WCR arms. Additional faint emission at $|z|\gtrsim40\,\Rsun$ near $x_{\rm sky}=0$ arises from regions of the contact surface far from the orbital plane, where shock elements are sparsely sampled; the resulting stripes reflect the ray spacing. The foreground star occults 14\% of the EM of the sub-grid elements. The same stellar disk is also visible in the map computed without local absorption.

The cooling layers responsible for most of the emission are located in the WCR wings. When weighted by their unabsorbed count rate, these layers have normal shock velocities $w_1\approx700$--$970\,\kms$ (16th--84th percentiles, with a median of $860\,\kms$), $\theta_{\rm esc}\approx1$--3 (median 1.6; Sect.~\ref{sect:subgrid_layer}), indicating partially radiative shocks, and X-ray-emitting thicknesses $l_{\rm X}\approx3.5$--18 grid cells (median 8.6). Approximately two thirds of the unabsorbed emission originates 15--40\,$\Rsun$ from the line of centers. The 1D tests (Sect.~\ref{sect:subgrid_tests}) show that, in such layers, the grid recovers $\lesssim10\%$ of the EM above $10^7$\,K. Resolving these structures would require cell sizes $\approx50$--100 times smaller, corresponding to $\gtrsim10^5$ times more cells if the entire WCR were uniformly refined in 3D.

For CWB2, the grid yields an intrinsic luminosity of $1.84\times10^{33}$\,erg\,s$^{-1}$, accounting for 60\% of the total intrinsic luminosity ($3.05\times10^{33}$\,erg\,s$^{-1}$) and 71\% of the ISM-corrected luminosity at $\varphi=0$. The grid captures emission from the fast, adiabatic shocks near the apex, where $w_1\approx1600\,\kms$ and $l_{\rm X}\approx140\,\Rsun$. In contrast, the sub-grid elements represent slower, oblique shocks in the WCR wings, with $w_1\approx420$--$970\,\kms$ (5th--95th percentiles). These shocks are partially radiative, with a median $\theta_{\rm esc}=0.84$, and unresolved, with a median $l_{\rm X}$ of 15 cells.

The sub-grid elements receive a kinetic power of $3.5\times10^{33}$\,erg\,s$^{-1}$, of which 73\% is radiated within $t_{\rm esc}$. Their emission is softer, with an EM-weighted $T_{\rm e}=5\times10^6$\,K compared with $1.5\times10^7$\,K for the grid component, and is therefore more strongly absorbed. Including this contribution increases the intrinsic luminosity by 66\% and the ISM-corrected luminosity at $\varphi=0$ by 41\%.

\subsection{Lightcurves and comparison with previous models}
\label{sect:tests_lc}

Our models differ from those of \citet{Pittard2009} and \citet{PittardParkin2010} in several respects. We adopt $\beta=1$ wind velocity laws that include radiative inhibition and braking (Appendix~\ref{app:forces}). In contrast, they integrate the CAK line force over the stellar disks, accounting for companion shadowing, and impose 1D CAK solutions within a three-cell-thick shell around each star. We also allow the unshocked winds to cool adiabatically below $10^4$\,K, whereas their models maintain them at this temperature. Photoionization heating, which keeps real winds near $10^4$\,K, is not included in our simulations. This omission does not affect the dynamics because the thermal pressure of the hypersonic winds is negligible, nor does it affect the absorption, since gas below $10^{4.5}$\,K is treated as neutral.

We calculate the emission out of electron--ion temperature and ionization equilibrium (VNEI), whereas they assume CIE with $T_{\rm e}=T$ (MEKAL). Our simulations also cover the full domain in the corotating frame, rather than half the domain reflected about the orbital plane in the inertial frame. Outside the WCR, we use stretched grids while maintaining the cell size within the WCR.

The absorber opacity is calculated using CLOUDY in their models, whereas we use CIE ion fractions and the cross sections of \citet{Verner1996} (Sect.~\ref{sect:absorption}). Most importantly, their X-ray emission is derived from the grid alone, while XCAPE also accounts for sub-grid emission. Differences of several tens of percent are therefore expected, even in regimes where both calculations are applicable.

\textit{Adiabatic system (CWB2).}
The intrinsic luminosity of the grid component (Sect.~\ref{sect:tests_grid}) agrees within 2\% with the value reported by \citet{PittardParkin2010}, $1.81\times10^{33}$\,erg\,s$^{-1}$. For the same EM distribution, assuming CIE would yield a luminosity 14\% higher. Including the sub-grid emission raises the total intrinsic luminosity to 1.7 times their value.

\begin{figure}
\centering
\includegraphics[width=0.9\columnwidth]{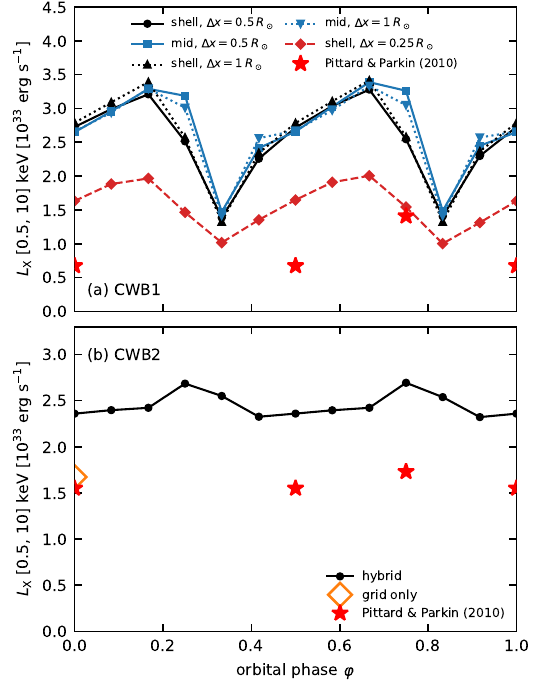}
\caption{ISM-corrected [0.5, 10]\,keV luminosity versus orbital phase for $i=90\degr$. (a) CWB1 for cell sizes of 1, 0.5, and $0.25\,\Rsun$, with the absorbing column of the sub-grid elements integrated either from the shell (default) or from midway between the shock and the shell (\opt{el\_pos}~\texttt{mid}). (b) CWB2, showing the total and grid-only emission. Stars indicate the conjunction and quadrature values reported by \citet{PittardParkin2010}.}
\label{fig:lc_tests}
\end{figure}

The ISM-corrected luminosity varies by $\approx15\%$ over the orbit, ranging from $2.32$ to $2.69\times10^{33}$\,erg\,s$^{-1}$, with maxima at quadrature (Fig.~\ref{fig:lc_tests}b). At conjunction, quadrature, and pole-on, the luminosities are $2.36$, $2.68$, and $3.08\times10^{33}$\,erg\,s$^{-1}$, respectively. These values are 1.52, 1.55, and 1.74 times those reported by \citet{PittardParkin2010} ($1.55$, $1.73$, and $1.77\times10^{33}$\,erg\,s$^{-1}$).

The orbital modulation is qualitatively similar in the two models: both show maxima at quadrature, while the highest luminosity occurs pole-on, when the LoS to the apex passes through the hot, relatively transparent WCR. The higher luminosity predicted by XCAPE is therefore primarily attributable to the additional sub-grid emission rather than to differences in absorption.

\textit{Partially radiative system (CWB1).}
The kinetic power entering the unresolved shocks is $2.5\times10^{34}$\,erg\,s$^{-1}$, of which 88\% is radiated within $t_{\rm esc}$. The ISM-corrected luminosity varies between $1.4$ and $3.3\times10^{33}$\,erg\,s$^{-1}$ (Fig.~\ref{fig:lc_tests}a), with narrow minima at $\varphi\approx0.33$ and 0.83, shortly after quadrature. At these phases, the LoS grazes the leading arm of the Coriolis-bent shell, increasing absorption and hardening the spectrum. Accordingly, the [2, 8]\,keV to [0.5, 2]\,keV flux ratio increases from 0.10 at the luminosity maxima to 0.24.

\citet{PittardParkin2010} report dips at similar phases (0.32 and 0.82), which they also attribute to absorption by the thin, dense cooled layer. In their model, however, the deepest minima occur shortly before conjunction, when stellar occultation hides the WCR apex, the main source of their hard emission. In XCAPE, the luminosity at conjunction is comparable to or higher than that at quadrature because the emission is dominated by the WCR wings. At $\varphi=0$, only 14\% of the sub-grid EM is occulted.

At conjunction, quadrature, and pole-on, our ISM-corrected luminosities are $2.73$, $2.55$, and $0.84\times10^{33}$\,erg\,s$^{-1}$, respectively. The corresponding values in \citet{PittardParkin2010} are $0.675$, $1.41$, and $0.654\times10^{33}$\,erg\,s$^{-1}$, giving ratios of 4.0, 1.8, and 1.3. Our intrinsic luminosity is $1.15\times10^{34}$\,erg\,s$^{-1}$, 3.7 times their value of $3.11\times10^{33}$\,erg\,s$^{-1}$. By comparison, the grid-only contribution is just $1.7\times10^{32}$\,erg\,s$^{-1}$, approximately 5\% of their intrinsic luminosity.

At the highest resolution ($\Delta x=0.25\,\Rsun$; Sect.~\ref{sect:tests_conv}), the ratios decrease to 2.4, 1.1, and 0.85 for the ISM-corrected luminosities at conjunction, quadrature, and pole-on, respectively, and to 2.6 for the intrinsic luminosity.

The discrepancy is therefore predominantly intrinsic, since the intrinsic luminosities already differ by a factor of 3.7. A neutral absorber would reduce the ISM-corrected luminosity of CWB1 by only 2--21\% (Sect.~\ref{sect:tests_syst}). Three effects may contribute to the difference.

First, the grid used by \citet{Pittard2009} captures substantially more X-ray-emitting plasma in layers similar to those dominating our emission ($\theta_{\rm esc}\approx1$--3 and $l_{\rm X}\approx3.5$--18 cells; Sect.~\ref{sect:tests_grid}), despite having a comparable number of cells. Our 1D tests show that a grid recovers only a fraction of the EM above $10^7$\,K in such layers, but the fraction recovered depends on the numerical scheme. At the same resolution, their calculation retains approximately 20 times more X-ray emission than our grid. The grid emission from partially radiative WCRs is thus strongly scheme-dependent. Without access to their code, however, we cannot determine what fraction of the emission their calculation misses.

Second, the sub-grid luminosity depends on the escape time (Eq.~\ref{eq:tesc}) and on the shock-velocity estimator, both of which introduce systematic uncertainties (Sect.~\ref{sect:tests_syst}). Third, the WCR-wing dynamics are resolution-dependent (Sect.~\ref{sect:tests_conv}). The comparison alone cannot establish which calculation is closer to the physical value.

\subsection{Convergence}
\label{sect:tests_conv}

Halving the CWB1 cell size from 1 to $0.5\,\Rsun$ changes the kinetic power entering unresolved shocks by only 1\% and the luminosity by $\leq6\%$ at all orbital phases (Fig.~\ref{fig:lc_tests}a). The absorbed grid-only emission in [0.5, 8]\,keV decreases from $9.7\times10^{31}$ to $6.6\times10^{31}$\,erg\,s$^{-1}$, but remains negligible.

The spectrum also hardens slightly: at $\varphi=0$, the [2, 8] to [0.5, 2]\,keV flux ratio increases from 0.09 to 0.13. This change is caused by the sub-grid emission rather than by absorption. The local-absorber transmission remains 0.24 at both resolutions, whereas the count-rate-weighted median normal shock velocity increases from 823 to $860\,\kms$, enhancing the hottest component. This is reflected in the increase of the unabsorbed [2.5, 8] to [0.5, 1.5]\,keV count ratio from 0.012 to 0.016.

A further refinement to $0.25\,\Rsun$ produces a more substantial change. The kinetic power of the unresolved shocks decreases by 23\% ($1.92\times10^{34}$ versus $2.50\times10^{34}$\,erg\,s$^{-1}$), while the luminosity decreases by 27--43\%, depending on orbital phase (Fig.~\ref{fig:lc_tests}a). The WCR remains stable and the phases of the minima are unchanged, although the maximum-to-minimum luminosity ratio decreases from 2.4 to 2.0.

This decrease is not due to snapshot variability: three snapshots spanning 0.4 orbits differ by $<2\%$ at $\varphi=0.17$. Nor does it originate in the inner WCR, where the shocks remain unchanged within $5\,\Rsun$ of the line of centers. Instead, the change arises in the WCR wings, 15--70\,$\Rsun$ from the line of centers, where the median normal shock velocity decreases by 8--12\% and the kinetic power by 19--46\%. For example, at distances of 15--25\,$\Rsun$ from the line of centers, the median velocity drops from 721 to $666\,\kms$, indicating that the shocks become more oblique to the incoming winds at higher resolution.

Because these slower shocks dominate the soft X-ray emission, the luminosity decreases by 26--44\% in [0.5, 2]\,keV and by 29--33\% in [2, 8]\,keV, so that the spectrum hardens at all phases except near the minima. As also found in other radiative WCRs \citep[e.g.,][]{Stevens1992, Kee2014}, the shocked layers in CWB1 are therefore not dynamically converged at the 3D resolutions currently affordable. This limitation originates in the HD model rather than in the synthesis: the sub-grid treatment reconstructs the emission associated with the kinetic power entering unresolved shocks, but cannot compensate for resolution-dependent changes in the WCR dynamics.

\subsection{Systematic uncertainties}
\label{sect:tests_syst}

\paragraph{Escape time.}
In CWB1, the layers dominating the emission have $\theta_{\rm esc}\approx1$, so their luminosity depends on the truncation of Eq.~\ref{eq:tesc}. Reducing $f_{\rm esc}$ from 1 to 0.5 and 0.25 lowers the fraction of kinetic power radiated by the layers from 88\% to 68\% and 44\%, respectively, and decreases the luminosity at $\varphi=0.17$ by 22\% and 50\%, with little change in spectral shape. A factor of 2 in $t_{\rm esc}$ (Sect.~\ref{sect:subgrid_limits}) thus changes the luminosity of this partially radiative model by $\approx20\%$.

\paragraph{Shock velocity.}
Assuming that the shocks are at rest in the corotating frame, which holds only for a strictly stationary WCR, increases the kinetic power entering the unresolved shocks of CWB1 by a factor of 1.46 ($3.65\times10^{34}$ versus $2.50\times10^{34}$\,erg\,s$^{-1}$; median $w_1$ over the elements 836 versus $641\,\kms$), the count rate by a factor of 1.7, and the [2, 8] to [0.5, 2]\,keV flux ratio from 0.10 to 0.19. With this estimator, the faster shocks have longer cooling lengths, and 14\% of the elements, carrying about one third of the kinetic power, have $l_{\rm X} > n_{\rm res}h$ and are left to the grid, which does not capture their emission; the factors above therefore refer to the unresolved elements. The mass flux through the elements is consistent with the shocked fraction of the winds for both estimators (1.04 and 1.03). Since neither the mass flux nor the energy budget distinguishes between the velocity estimators in this regime (Appendix~\ref{app:valid_energy}), their choice is a systematic uncertainty and would increase the discrepancy with \citet{PittardParkin2010}.

To quantify how velocity errors propagate into the observables, we scaled the normal shock velocities of all CWB1 elements by $s=0.8$--1.2, keeping the mass flux proportional to $s$. The kinetic power scales as $s^{3.0}$ and the radiated power as $s^{2.4}$, because faster shocks cool more slowly and are truncated earlier. The absorbed count rate scales on average as $s^{4.5}$ over $s = 0.8$--1.2 ($s^{4.3}$ in [0.5, 2]\,keV and $s^{7.4}$ in [2, 8]\,keV), with a local slope decreasing from $\approx 5.6$ to $\approx 3.0$ as $s$ increases. Since the post-shock temperatures ($k_{\rm B}T_{\rm s}\approx0.6$--1\,keV) lie near the lower end of the X-ray band, the count rate samples the exponential tail of the emission from the hottest layers: a 10\% change in $w_1$ therefore changes the count rate by $-41\%$ or $+46\%$ for $s=0.9$ and 1.1, respectively, and the hardness ratio by approximately 30\%. In CWB2, the sub-grid emission scales as $s^{4.2}$, whereas the total emission scales only as $s^{1.0}$ because it is dominated by the grid. The shock velocity is thus the most critical input to the sub-grid synthesis in partially radiative WCRs, with a much stronger impact on the X-ray count rate than implied by the $L_{\rm kin}\propto w_1^3$ scaling alone.

\paragraph{Position of the emission.}
By default, the absorbing column of each sub-grid element is integrated from the shell, the cold, dense layer of cooled gas at the contact discontinuity (Sect.~\ref{sect:subgrid_elements}), although the cooling layer lies between the shock and the shell. In CWB1, placing the emission halfway between them changes the luminosity by $\leq7\%$ at most phases, but by 27\% at quadrature ($\varphi=0.25$), when the LoS grazes the shell, and by a factor of 2.5 pole-on (ISM-corrected luminosities of $0.84$ and $2.13\times10^{33}$\,erg\,s$^{-1}$). In the latter geometry, the LoSs from the elements near the apex run almost parallel to the shell, which is nearly planar there and contains the polar direction. The pole-on value reported by \citet{PittardParkin2010}, $0.65\times10^{33}$\,erg\,s$^{-1}$, is closer to our default result. The sub-cell emission position is therefore a significant source of uncertainty mainly for LoSs grazing a relatively smooth shell.

\paragraph{Ionization of the absorber.}
With a neutral absorber (option \opt{abs\_ion}~\texttt{none}), the ISM-corrected luminosity of CWB1 decreases by 2\%, 8\%, and 21\% at conjunction, quadrature, and pole-on, respectively. Gas hotter than $10^6$\,K accounts for only 0.5\% of the absorber mass in this model. In CWB2, where this fraction is 14\%, the luminosity decreases by 9\%, 32\%, and a factor of 2.2, respectively, because the LoSs to the apex pass through the hot WCR. Excluding gas above $10^6$\,K from the absorber yields luminosities within 1\% of those obtained with the CIE absorber. The ionization state of the absorber is therefore particularly important for adiabatic WCRs and LoSs crossing the hot shocked region. The remaining uncertainty, associated with NEI and wind photoionization (Sect.~\ref{sect:absorption}), mainly affects gas at $10^5$--$3\times10^6$\,K, which contributes only a small fraction of the column in both test models.

\section{What XCAPE provides and how to use it}
\label{sect:tests_accuracy}

The numerical components of XCAPE reproduce exact or independent calculations within a few percent (Table~\ref{tab:tests}). These numerical accuracies should not be confused with the accuracy of the physical predictions, which also depends on the underlying HD solution and the assumptions of the sub-grid model.

The most robust predictions are those primarily determined by the WCR geometry and its absorbers. These include the phases of lightcurve features, which remain stable with resolution in our tests (Sect.~\ref{sect:tests_conv}), the regions contributing to the emission, the absorbing columns along individual LoSs, and, presumably, trends in observables with system parameters when models are synthesized using consistent settings. Spectra and absolute luminosities are more sensitive to the shock normal velocity, to which the count rate scales steeply (on average as $w_1^{4.5}$ in CWB1, because the post-shock temperatures lie near the lower edge of the X-ray band; Sect.~\ref{sect:tests_syst}), and, in partially radiative WCRs, to the escape time. Conserving the kinetic power is thus necessary but not sufficient for an accurate luminosity. In our partially radiative test model, variations in these assumptions produce luminosity differences of order a factor of two. The escape time matters less in strongly radiative WCRs ($\theta_{\rm esc}\gg1$), and the sub-grid model matters less in adiabatic WCRs, where the emission is dominated by the grid. The steady, planar layer model does not account for instabilities, mixing, or conduction; the absorber ionization is computed in CIE; and XCAPE corrects for unresolved cooling layers, but not for resolution-dependent deficiencies in the WCR dynamics.

Based on these results, we recommend the following practice. (i) Diagnose the shock regime using the distributions of $\theta_{\rm esc}$ and $l_{\rm X}/h$ provided by XCAPE, together with the fraction of emission originating from the grid. (ii) Estimate systematic uncertainties in absolute luminosities by varying the escape time ($f_{\rm esc}=0.5$--1), the shock-velocity estimator, and, for LoSs grazing the shell, the assumed emission position (\opt{el\_pos}); these tests require only a few additional syntheses of a single snapshot. (iii) Compare models synthesized with identical settings, since relative differences are generally more robust than absolute luminosities. (iv) For circular binaries, use ensemble lightcurves in the corotating frame (Sect.~\ref{sect:outputs}) to distinguish orbital modulation from intrinsic WCR variability. (v) Assess the convergence of the underlying HD solution by comparing at least two resolutions. (vi) Include the ionized absorber (\opt{abs\_ion}~\texttt{cie}) and, when non-negligible relative to the interstellar column, account for the wind contribution outside the computational domain (Sect.~\ref{sect:absorption}).

These conclusions are based on two O+O test models, one partially radiative and one adiabatic, which sample two commonly encountered CWB regimes and provide independent benchmarks for the method. Strongly radiative WCRs, particularly those in close WR binaries, are not tested here. Their thin-shell instabilities and unresolved cooling structures require dedicated 3D convergence studies, and the accuracy of XCAPE in this regime remains to be established (see \citealt{OrlandoWR20a} for an application with a dedicated resolution study).

\section{Summary and conclusions}
\label{sect:summary}

We presented XCAPE, a code for synthesizing the thermal X-ray emission of colliding-wind binaries from 3D HD/MHD simulations. XCAPE combines the emission of grid-resolved plasma with that of unresolved radiative cooling layers, modeled as steady 1D layers whose properties are derived from shock elements identified along rays cast from the stars. Absorption is applied in photon space using the column density along the LoS to each emitting element. Our main findings are summarized below.

\begin{itemize}
\item[--] In radiative WCRs, grid-based synthesis alone does not reliably recover the hot emission measure. In our 1D tests, resolving the cooling layers requires $\approx300$--500 cells per $l_{\rm X}$, a number that depends on the numerical scheme, while numerical mixing and overcooling can collapse the WCR into a cold shell only a few cells thick (Sect.~\ref{sect:subgrid_tests}).

\item[--] The layer model reproduces time-dependent 1D calculations to within 1\%, and the ray-based shock elements recover the kinetic power entering unresolved shocks to within $\approx2\%$. The synthesized emission changes by $<1\%$ when the resolution threshold is raised from 128 to 512 cells or the number of rays is doubled; the sub-grid treatment also converges to within 5\% in the tested 2D colliding-wind models (Sect.~\ref{sect:subgrid_tests}).

\item[--] In the adiabatic test model, the intrinsic luminosity of the grid-resolved plasma agrees with that of \citet{PittardParkin2010} within 2\%. The additional emission from the unresolved shocks increases the total intrinsic luminosity by 66\%, while preserving the same orbital modulation. In the partially radiative model, the sub-grid component accounts for 98--99\% of the emission. Although the luminosity changes by $\leq6\%$ when the cell size is reduced from 1 to $0.5\,\Rsun$, it decreases by 27--43\% at $0.25\,\Rsun$, as the shocks in the WCR wings become more oblique. The resulting intrinsic luminosity is 2.6 times that of \citet{PittardParkin2010}. Their grid retains approximately 20 times more X-ray emission than ours at the same resolution, suggesting a strong numerical-scheme dependence of grid-based emission in partially radiative WCRs (Sect.~\ref{sect:tests}).

\item[--] The phases of orbital modulation are robust in our tests, whereas absolute luminosities are more uncertain. In the partially radiative model, a factor of 2 in the escape time changes the luminosity by $\approx 20\%$ (by a factor of 2 for a factor of 4), and the choice of the shock-velocity estimator by a factor of $\approx 1.7$, with the count rate scaling steeply with shock velocity ($\propto w_1^{4.5}$ in the \textit{Chandra} band). Further uncertainties arise from resolution-dependent WCR dynamics, the sub-cell position of the emission for LoSs grazing the shell, and the ionization state of the absorber. In particular, a neutral absorber can underestimate the transmitted luminosity by up to a factor of 2 for LoSs crossing an adiabatic WCR (Sects.~\ref{sect:tests_conv} and \ref{sect:tests_syst}).
\end{itemize}

XCAPE provides spectra, maps, EM distributions, and lightcurves that can be compared directly with observations from current and future X-ray observatories, including the emission of unresolved radiative shocks and the absorption through the structured WCR, which grid-based synthesis alone cannot reliably provide. When used as recommended in Sect.~\ref{sect:tests_accuracy}, XCAPE enables robust comparisons of WCR geometry and absorbing structures, and of models synthesized with identical settings, while absolute luminosities in partially radiative systems should be regarded as uncertain at approximately the factor-of-two level.

The present implementation reads \textsc{pluto} outputs and is tailored to colliding-wind binaries, but the underlying framework can be extended to other systems with unresolved radiative shocks. This requires adapting the shock identification and escape-time prescription to the geometry and dynamics of each application. Potential targets include supernovae interacting with dense circumstellar media \citep[e.g.,][]{Orlando2024}, nova blast waves in red-giant winds \citep[e.g.,][]{Orlando2017, Orlando2025b}, accretion shocks in young stars \citep[e.g.,][]{Orlando2013, Matsakos2013}, and protostellar jets \citep[e.g.,][]{Bonito2011, Ustamujic2016}.

Future developments include treating NEI and photoionization in the absorber, accounting for secondary shocks within the WCR, and implementing a magnetized cooling-layer model validated against MHD simulations of radiative shocks (e.g., \citealt{Petruk2016, Petruk2018}). Coupling XCAPE to adaptive-mesh-refinement simulations is another promising direction.

\section*{Data and code availability}
XCAPE is distributed under the GNU General Public License (version 3) from \url{https://xcape-code.github.io/}; access is granted upon registration (name, affiliation, and intended use) through the form on the same website. The version used in this paper is tagged as release v1.2.0. We ask users to cite this paper in publications based on the code. The distribution includes, as examples, the photon tables and an example response for \textit{Chandra}/ACIS-I, the tools to build new tables, the validation tests (including an installation test that synthesizes a uniform hot sphere without simulation data), the option files of the CWB1 and CWB2 test models, and a user manual with the complete list of options. XCAPE runs from the command line with a plain-text option file, or through a browser console that previews the spectra, the maps, and the EM distributions.

\begin{acknowledgements}
The \textsc{pluto} code is developed at the Turin Astronomical Observatory (Italy) in collaboration with the Department of General Physics of Turin University (Italy) and the SCAI Department of CINECA (Italy). We acknowledge EuroHPC JU for awarding the project ID EHPC-BEN-2026B08-072 access to 2000 node hours on LEONARDO, hosted by CINECA (Italy). Additional computations were carried out on the HPC system MEUSA at the SCAN (Sistema di Calcolo per l'Astrofisica Numerica) facility for HPC at INAF-Osservatorio Astronomico di Palermo. Claude AI has been used for language editing and code debugging and testing.
\end{acknowledgements}

\bibliographystyle{aa}
\bibliography{references_xcape}

@ARTICLE{Antokhin2004,
       author = {{Antokhin}, I.~I. and {Owocki}, S.~P. and {Brown}, J.~C.},
        title = "{A Steady, Radiative-Shock Method for Computing X-Ray Emission from Colliding Stellar Winds in Close, Massive-Star Binaries}",
      journal = {\apj},
         year = 2004,
        month = aug,
       volume = {611},
       number = {1},
        pages = {434-451},
          doi = {10.1086/422093},
       adsurl = {https://ui.adsabs.harvard.edu/abs/2004ApJ...611..434A}
}

@ARTICLE{Ustamujic2016,
       author = {{Ustamujic}, S. and {Orlando}, S. and {Bonito}, R. and {Miceli}, M. and {G{\'o}mez de Castro}, A.~I. and {L{\'o}pez-Santiago}, J.},
        title = "{Formation of X-ray emitting stationary shocks in magnetized protostellar jets}",
      journal = {\aap},
         year = 2016,
        month = dec,
       volume = {596},
          eid = {A99},
        pages = {A99},
          doi = {10.1051/0004-6361/201628712},
archivePrefix = {arXiv},
       eprint = {1607.08172},
 primaryClass = {astro-ph.SR},
       adsurl = {https://scixplorer.org/abs/2016A&A...596A..99U}
}

@ARTICLE{Bonito2011,
       author = {{Bonito}, R. and {Orlando}, S. and {Miceli}, M. and {Peres}, G. and {Micela}, G. and {Favata}, F.},
        title = "{X-Ray Emission from Protostellar Jet HH 154: The First Evidence of a Diamond Shock?}",
      journal = {\apj},
         year = 2011,
        month = aug,
       volume = {737},
       number = {2},
          eid = {54},
        pages = {54},
          doi = {10.1088/0004-637X/737/2/54},
archivePrefix = {arXiv},
       eprint = {1105.4081},
 primaryClass = {astro-ph.SR},
       adsurl = {https://scixplorer.org/abs/2011ApJ...737...54B}
}

@ARTICLE{Matsakos2013,
       author = {{Matsakos}, T. and {Chi{\`e}ze}, J.-P. and {Stehl{\'e}}, C. and {Gonz{\'a}lez}, M. and {Ibgui}, L. and {de S{\'a}}, L. and {Lanz}, T. and {Orlando}, S. and {Bonito}, R. and {Argiroffi}, C. and et al.},
        title = "{YSO accretion shocks: magnetic, chromospheric or stochastic flow effects can suppress fluctuations of X-ray emission}",
      journal = {\aap},
         year = 2013,
        month = sep,
       volume = {557},
          eid = {A69},
        pages = {A69},
          doi = {10.1051/0004-6361/201321820},
archivePrefix = {arXiv},
       eprint = {1307.5389},
 primaryClass = {astro-ph.SR},
       adsurl = {https://scixplorer.org/abs/2013A&A...557A..69M}
}

@ARTICLE{Orlando2013,
       author = {{Orlando}, S. and {Bonito}, R. and {Argiroffi}, C. and {Reale}, F. and {Peres}, G. and {Miceli}, M. and {Matsakos}, T. and {Stehl{\'e}}, C. and {Ibgui}, L. and {de Sa}, L. and et al.},
        title = "{Radiative accretion shocks along nonuniform stellar magnetic fields in classical T Tauri stars}",
      journal = {\aap},
         year = 2013,
        month = nov,
       volume = {559},
          eid = {A127},
        pages = {A127},
          doi = {10.1051/0004-6361/201322076},
archivePrefix = {arXiv},
       eprint = {1309.5038},
 primaryClass = {astro-ph.SR},
       adsurl = {https://scixplorer.org/abs/2013A&A...559A.127O}
}

@ARTICLE{Orlando2017,
       author = {{Orlando}, Salvatore and {Drake}, Jeremy J. and {Miceli}, Marco},
        title = "{Origin of asymmetries in X-ray emission lines from the blast wave of the 2014 outburst of nova V745 Sco}",
      journal = {\mnras},
         year = 2017,
        month = feb,
       volume = {464},
       number = {4},
        pages = {5003-5017},
          doi = {10.1093/mnras/stw2718},
archivePrefix = {arXiv},
       eprint = {1610.05692},
 primaryClass = {astro-ph.HE},
       adsurl = {https://scixplorer.org/abs/2017MNRAS.464.5003O}
}

@INPROCEEDINGS{Arnaud1996,
       author = {{Arnaud}, K.~A.},
        title = "{XSPEC: The First Ten Years}",
    booktitle = {Astronomical Data Analysis Software and Systems V},
         year = 1996,
       editor = {{Jacoby}, George H. and {Barnes}, Jeannette},
       series = {Astronomical Society of the Pacific Conference Series},
       volume = {101},
        month = jan,
        pages = {17},
       adsurl = {https://ui.adsabs.harvard.edu/abs/1996ASPC..101...17A}
}

@ARTICLE{Borkowski2001,
       author = {{Borkowski}, K.~J. and {Lyerly}, W.~J. and {Reynolds}, S.~P.},
        title = "{Supernova Remnants in the Sedov Expansion Phase: Thermal X-Ray Emission}",
      journal = {\apj},
         year = 2001,
        month = feb,
       volume = {548},
       number = {2},
        pages = {820-835},
          doi = {10.1086/319011},
archivePrefix = {arXiv},
       eprint = {astro-ph/0008066},
       adsurl = {https://ui.adsabs.harvard.edu/abs/2001ApJ...548..820B}
}

@ARTICLE{Chevalier1982,
       author = {{Chevalier}, R.~A. and {Imamura}, J.~N.},
        title = "{Linear analysis of an oscillatory instability of radiative shock waves}",
      journal = {\apj},
         year = 1982,
        month = oct,
       volume = {261},
        pages = {543},
          doi = {10.1086/160364},
       adsurl = {https://ui.adsabs.harvard.edu/abs/1982ApJ...261..543C}
}

@ARTICLE{Foster2020,
       author = {{Foster}, A.~R. and {Heuer}, K.},
        title = "{PyAtomDB: Extending the AtomDB Atomic Database to Model New Plasma Processes and Uncertainties}",
      journal = {Atoms},
         year = 2020,
       volume = {8},
       number = {3},
          eid = {49},
        pages = {49},
          doi = {10.3390/atoms8030049},
       adsurl = {https://ui.adsabs.harvard.edu/abs/2020Atoms...8...49F}
}

@ARTICLE{Ghavamian2007,
       author = {{Ghavamian}, P. and {Laming}, J.~M. and {Rakowski}, C.~E.},
        title = "{A Physical Relationship between Electron-Proton Temperature Equilibration and Mach Number in Fast Collisionless Shocks}",
      journal = {\apjl},
         year = 2007,
       volume = {654},
       number = {1},
        pages = {L69-L72},
          doi = {10.1086/510740},
archivePrefix = {arXiv},
       eprint = {astro-ph/0611306},
       adsurl = {https://ui.adsabs.harvard.edu/abs/2007ApJ...654L..69G}
}

@ARTICLE{Kee2014,
       author = {{Kee}, N.~D. and {Owocki}, S.~P. and {ud-Doula}, A.},
        title = "{Suppression of X-rays from radiative shocks by their thin-shell instability}",
      journal = {\mnras},
         year = 2014,
       volume = {438},
       number = {4},
        pages = {3557-3567},
          doi = {10.1093/mnras/stt2475},
archivePrefix = {arXiv},
       eprint = {1401.2063},
 primaryClass = {astro-ph.SR},
       adsurl = {https://ui.adsabs.harvard.edu/abs/2014MNRAS.438.3557K}
}

@ARTICLE{Lamberts2012,
       author = {{Lamberts}, A. and {Dubus}, G. and {Lesur}, G. and {Fromang}, S.},
        title = "{Impact of orbital motion on the structure and stability of adiabatic shocks in colliding wind binaries}",
      journal = {\aap},
         year = 2012,
        month = oct,
       volume = {546},
          eid = {A60},
        pages = {A60},
          doi = {10.1051/0004-6361/201219006},
archivePrefix = {arXiv},
       eprint = {1202.2060},
 primaryClass = {astro-ph.SR},
       adsurl = {https://ui.adsabs.harvard.edu/abs/2012A&A...546A..60L}
}

@ARTICLE{Miceli2019,
       author = {{Miceli}, M. and {Orlando}, S. and {Burrows}, D.~N. and {Frank}, K.~A. and {Argiroffi}, C. and {Reale}, F. and {Peres}, G. and {Petruk}, O. and {Bocchino}, F.},
        title = "{Collisionless shock heating of heavy ions in SN 1987A}",
      journal = {Nature Astronomy},
         year = 2019,
        month = mar,
       volume = {3},
       number = {3},
        pages = {236-241},
          doi = {10.1038/s41550-018-0677-8},
       adsurl = {https://ui.adsabs.harvard.edu/abs/2019NatAs...3..236M}
}

@ARTICLE{Mignone2007,
       author = {{Mignone}, A. and {Bodo}, G. and {Massaglia}, S. and {Matsakos}, T. and {Tesileanu}, O. and {Zanni}, C. and {Ferrari}, A.},
        title = "{PLUTO: A Numerical Code for Computational Astrophysics}",
      journal = {\apjs},
         year = 2007,
       volume = {170},
       number = {1},
        pages = {228-242},
          doi = {10.1086/513316},
archivePrefix = {arXiv},
       eprint = {astro-ph/0701854},
 primaryClass = {astro-ph},
       adsurl = {https://ui.adsabs.harvard.edu/abs/2007ApJS..170..228M}
}

@ARTICLE{Mignone2012,
       author = {{Mignone}, A. and {Zanni}, C. and {Tzeferacos}, P. and {van Straalen}, B. and {Colella}, P. and {Bodo}, G.},
        title = "{The PLUTO Code for Adaptive Mesh Computations in Astrophysical Fluid Dynamics}",
      journal = {\apjs},
         year = 2012,
       volume = {198},
       number = {1},
          eid = {7},
        pages = {7},
          doi = {10.1088/0067-0049/198/1/7},
archivePrefix = {arXiv},
       eprint = {1110.0740},
 primaryClass = {astro-ph.IM},
       adsurl = {https://ui.adsabs.harvard.edu/abs/2012ApJS..198....7M}
}

@techreport{NRL,
  author      = {Beresnyak, A.},
  title       = {{2023 NRL Plasma Formulary}},
  institution = {Plasma Physics Division, Naval Research Laboratory},
  address     = {Washington, DC},
  year        = {2023}
}

@ARTICLE{Orlando2009,
       author = {{Orlando}, S. and {Drake}, J.~J. and {Laming}, J.~M.},
        title = "{Three-dimensional modeling of the asymmetric blast wave from the 2006 outburst of RS Ophiuchi: Early X-ray emission}",
      journal = {\aap},
         year = 2009,
       volume = {493},
       number = {3},
        pages = {1049-1059},
          doi = {10.1051/0004-6361:200810109},
archivePrefix = {arXiv},
       eprint = {0811.3941},
 primaryClass = {astro-ph},
       adsurl = {https://ui.adsabs.harvard.edu/abs/2009A&A...493.1049O}
}

@ARTICLE{Orlando2015,
       author = {{Orlando}, S. and {Miceli}, M. and {Pumo}, M.~L. and {Bocchino}, F.},
        title = "{Supernova 1987A: A Template to Link Supernovae to Their Remnants}",
      journal = {\apj},
         year = 2015,
        month = sep,
       volume = {810},
       number = {2},
          eid = {168},
        pages = {168},
          doi = {10.1088/0004-637X/810/2/168},
       adsurl = {https://ui.adsabs.harvard.edu/abs/2015ApJ...810..168O}
}

@ARTICLE{Orlando2024,
       author = {{Orlando}, S. and {Greco}, E. and {Hirai}, R. and {Matsuoka}, T. and {Miceli}, M. and {Nagataki}, S. and {Ono}, M. and {Chen}, K. -J. and {Milisavljevic}, D. and {Patnaude}, D. and {Bocchino}, F. and {Elias-Rosa}, N.},
        title = "{Constraining the Circumstellar Medium Structure and Progenitor Mass-loss History of Interacting Supernovae Through 3D Hydrodynamic Modeling: The Case of SN 2014C}",
      journal = {\apj},
         year = 2024,
        month = dec,
       volume = {977},
       number = {1},
          eid = {118},
        pages = {118},
          doi = {10.3847/1538-4357/ad8ac8},
archivePrefix = {arXiv},
       eprint = {2410.17699},
 primaryClass = {astro-ph.HE},
       adsurl = {https://ui.adsabs.harvard.edu/abs/2024ApJ...977..118O}
}

@ARTICLE{Orlando2025a,
       author = {{Orlando}, S. and {Miceli}, M. and {Ono}, M. and {Nagataki}, S. and {Aloy}, M. -A. and {Bocchino}, F. and {Gabler}, M. and {Giudici}, B. and {Giuffrida}, R. and {Greco}, E. and {La Malfa}, G. and {Lee}, S. -H. and {Obergaulinger}, M. and {Petruk}, O. and {Sapienza}, V. and {Ustamujic}, S. and {Weng}, J.},
        title = "{Tracing the ejecta structure of supernova 1987A: Insights and diagnostics from 3D magnetohydrodynamic simulations}",
      journal = {\aap},
         year = 2025,
        month = jul,
       volume = {699},
          eid = {A305},
        pages = {A305},
          doi = {10.1051/0004-6361/202554862},
archivePrefix = {arXiv},
       eprint = {2504.19896},
 primaryClass = {astro-ph.HE},
       adsurl = {https://ui.adsabs.harvard.edu/abs/2025A&A...699A.305O}
}

@ARTICLE{Orlando2025b,
       author = {{Orlando}, S. and {Chomiuk}, L. and {Drake}, J.~J. and {Miceli}, M. and {Bocchino}, F. and {Petruk}, O.},
        title = "{Predicting the X-ray signatures of the imminent T Coronae Borealis outburst through 3D hydrodynamic modeling}",
      journal = {\aap},
         year = 2025,
       volume = {704},
          eid = {A144},
        pages = {A144},
          doi = {10.1051/0004-6361/202556617},
archivePrefix = {arXiv},
       eprint = {2507.20334},
 primaryClass = {astro-ph.HE},
       adsurl = {https://ui.adsabs.harvard.edu/abs/2025A&A...704A.144O}
}

@ARTICLE{Owocki2013,
       author = {{Owocki}, S.~P. and {Sundqvist}, J.~O. and {Cohen}, D.~H. and {Gayley}, K.~G.},
        title = "{Thin-shell mixing in radiative wind-shocks and the L$_{x}$ $\sim$ L$_{bol}$ scaling of O-star X-rays}",
      journal = {\mnras},
         year = 2013,
       volume = {429},
       number = {4},
        pages = {3379-3389},
          doi = {10.1093/mnras/sts599},
archivePrefix = {arXiv},
       eprint = {1212.4235},
 primaryClass = {astro-ph.SR},
       adsurl = {https://ui.adsabs.harvard.edu/abs/2013MNRAS.429.3379O}
}

@ARTICLE{Parkin2009,
       author = {{Parkin}, E.~R. and {Pittard}, J.~M. and {Corcoran}, M.~F. and {Hamaguchi}, K. and {Stevens}, I.~R.},
        title = "{3D modelling of the colliding winds in {\ensuremath{\eta}} Carinae - evidence for radiative inhibition}",
      journal = {\mnras},
         year = 2009,
        month = apr,
       volume = {394},
       number = {4},
        pages = {1758-1774},
          doi = {10.1111/j.1365-2966.2009.14475.x},
archivePrefix = {arXiv},
       eprint = {0901.0862},
 primaryClass = {astro-ph.HE},
       adsurl = {https://ui.adsabs.harvard.edu/abs/2009MNRAS.394.1758P}
}

@ARTICLE{Parkin2011,
       author = {{Parkin}, E.~R. and {Pittard}, J.~M. and {Corcoran}, M.~F. and {Hamaguchi}, K.},
        title = "{Spiraling Out of Control: Three-dimensional Hydrodynamical Modeling of the Colliding Winds in {\ensuremath{\eta}} Carinae}",
      journal = {\apj},
         year = 2011,
        month = jan,
       volume = {726},
       number = {2},
          eid = {105},
        pages = {105},
          doi = {10.1088/0004-637X/726/2/105},
archivePrefix = {arXiv},
       eprint = {1011.0778},
 primaryClass = {astro-ph.HE},
       adsurl = {https://ui.adsabs.harvard.edu/abs/2011ApJ...726..105P}
}

@ARTICLE{ParkinPittard2010,
       author = {{Parkin}, E.~R. and {Pittard}, J.~M.},
        title = "{Numerical heat conduction in hydrodynamical models of colliding hypersonic flows}",
      journal = {\mnras},
         year = 2010,
       volume = {406},
       number = {4},
        pages = {2373-2385},
          doi = {10.1111/j.1365-2966.2010.16888.x},
archivePrefix = {arXiv},
       eprint = {1004.3753},
 primaryClass = {astro-ph.SR},
       adsurl = {https://ui.adsabs.harvard.edu/abs/2010MNRAS.406.2373P}
}

@ARTICLE{Pittard2009,
       author = {{Pittard}, J.~M.},
        title = "{3D models of radiatively driven colliding winds in massive O+O star binaries - I. Hydrodynamics}",
      journal = {\mnras},
         year = 2009,
        month = jul,
       volume = {396},
       number = {3},
        pages = {1743-1763},
          doi = {10.1111/j.1365-2966.2009.14857.x},
archivePrefix = {arXiv},
       eprint = {0904.0164},
 primaryClass = {astro-ph.SR},
       adsurl = {https://ui.adsabs.harvard.edu/abs/2009MNRAS.396.1743P}
}

@ARTICLE{PittardDawson2018,
       author = {{Pittard}, J.~M. and {Dawson}, B.},
        title = "{Colliding stellar winds structure and X-ray emission}",
      journal = {\mnras},
         year = 2018,
        month = jul,
       volume = {477},
       number = {4},
        pages = {5640-5645},
          doi = {10.1093/mnras/sty1025},
archivePrefix = {arXiv},
       eprint = {1804.05672},
 primaryClass = {astro-ph.SR},
       adsurl = {https://ui.adsabs.harvard.edu/abs/2018MNRAS.477.5640P}
}

@ARTICLE{PittardParkin2010,
       author = {{Pittard}, J.~M. and {Parkin}, E.~R.},
        title = "{3D models of radiatively driven colliding winds in massive O+O star binaries - III. Thermal X-ray emission}",
      journal = {\mnras},
         year = 2010,
        month = apr,
       volume = {403},
       number = {4},
        pages = {1657-1683},
          doi = {10.1111/j.1365-2966.2010.15776.x},
archivePrefix = {arXiv},
       eprint = {0909.4383},
 primaryClass = {astro-ph.SR},
       adsurl = {https://ui.adsabs.harvard.edu/abs/2010MNRAS.403.1657P}
}

@ARTICLE{RauwNaze2016,
       author = {{Rauw}, Gregor and {Naz{\'e}}, Ya{\"e}l},
        title = "{X-ray emission from interacting wind massive binaries: A review of 15 years of progress}",
      journal = {Advances in Space Research},
         year = 2016,
        month = sep,
       volume = {58},
       number = {5},
        pages = {761-781},
          doi = {10.1016/j.asr.2015.09.026},
archivePrefix = {arXiv},
       eprint = {1509.06480},
 primaryClass = {astro-ph.SR},
       adsurl = {https://ui.adsabs.harvard.edu/abs/2016AdSpR..58..761R}
}

@ARTICLE{Smith2001,
       author = {{Smith}, R.~K. and {Brickhouse}, N.~S. and {Liedahl}, D.~A. and {Raymond}, J.~C.},
        title = "{Collisional Plasma Models with APEC/APED: Emission-Line Diagnostics of Hydrogen-like and Helium-like Ions}",
      journal = {\apjl},
         year = 2001,
        month = aug,
       volume = {556},
       number = {2},
        pages = {L91-L95},
          doi = {10.1086/322992},
       adsurl = {https://ui.adsabs.harvard.edu/abs/2001ApJ...556L..91S}
}

@ARTICLE{SteinbergMetzger2018,
       author = {{Steinberg}, Elad and {Metzger}, Brian D.},
        title = "{The multidimensional structure of radiative shocks: suppressed thermal X-rays and relativistic ion acceleration}",
      journal = {\mnras},
         year = 2018,
       volume = {479},
       number = {1},
        pages = {687-702},
          doi = {10.1093/mnras/sty1641},
       eprint = {1805.03223},
 archivePrefix = {arXiv},
       adsurl = {https://ui.adsabs.harvard.edu/abs/2018MNRAS.479..687S}
}

@ARTICLE{Stevens1992,
       author = {{Stevens}, Ian R. and {Blondin}, John M. and {Pollock}, A.~M.~T.},
        title = "{Colliding Winds from Early-Type Stars in Binary Systems}",
      journal = {\apj},
         year = 1992,
       volume = {386},
        pages = {265},
          doi = {10.1086/171013},
       adsurl = {https://ui.adsabs.harvard.edu/abs/1992ApJ...386..265S}
}

@ARTICLE{Vishniac1994,
       author = {{Vishniac}, E.~T.},
        title = "{Nonlinear Instabilities in Shock-bounded Slabs}",
      journal = {\apj},
         year = 1994,
        month = jun,
       volume = {428},
        pages = {186},
          doi = {10.1086/174231},
       adsurl = {https://ui.adsabs.harvard.edu/abs/1994ApJ...428..186V}
}

@ARTICLE{Wilms2000,
       author = {{Wilms}, J. and {Allen}, A. and {McCray}, R.},
        title = "{On the Absorption of X-Rays in the Interstellar Medium}",
      journal = {\apj},
         year = 2000,
        month = oct,
       volume = {542},
       number = {2},
        pages = {914-924},
          doi = {10.1086/317016},
       adsurl = {https://ui.adsabs.harvard.edu/abs/2000ApJ...542..914W}
}

@ARTICLE{Richardson1972,
       author = {{Richardson}, William Hadley},
        title = "{Bayesian-Based Iterative Method of Image Restoration}",
      journal = {Journal of the Optical Society of America},
         year = 1972,
       volume = {62},
       number = {1},
        pages = {55},
          doi = {10.1364/JOSA.62.000055},
       adsurl = {https://ui.adsabs.harvard.edu/abs/1972JOSA...62...55R}
}

@ARTICLE{Lucy1974,
       author = {{Lucy}, L.~B.},
        title = "{An iterative technique for the rectification of observed distributions}",
      journal = {\aj},
         year = 1974,
       volume = {79},
        pages = {745},
          doi = {10.1086/111605},
       adsurl = {https://ui.adsabs.harvard.edu/abs/1974AJ.....79..745L}
}

@ARTICLE{Elam2002,
       author = {{Elam}, W.~T. and {Ravel}, B.~D. and {Sieber}, J.~R.},
        title = "{A new atomic database for X-ray spectroscopic calculations}",
      journal = {Radiation Physics and Chemistry},
         year = 2002,
       volume = {63},
       number = {2},
        pages = {121-128},
          doi = {10.1016/S0969-806X(01)00227-4}
}

@INPROCEEDINGS{AmanatidesWoo1987,
       author = {{Amanatides}, J. and {Woo}, A.},
        title = "{A fast voxel traversal algorithm for ray tracing}",
    booktitle = {Eurographics 1987 -- Technical Papers},
    publisher = {The Eurographics Association},
         year = 1987,
          doi = {10.2312/egtp.19871000}
}

@ARTICLE{OrlandoWR20a,
       author = {{Orlando}, S. and {Pillitteri}, I. and {Anastasopoulou}, K. and others},
        title = "{3D hydrodynamic modeling of the Coriolis-deflected cold shell in WR 20a: On the origin of the phase-shifted X-ray modulation}",
      journal = {\aap},
         year = 2026,
         note = {submitted}
}

@ARTICLE{Castor1975,
       author = {{Castor}, J.~I. and {Abbott}, D.~C. and {Klein}, R.~I.},
        title = "{Radiation-driven winds in Of stars}",
      journal = {\apj},
         year = 1975,
       volume = {195},
        pages = {157-174},
          doi = {10.1086/153315},
       adsurl = {https://ui.adsabs.harvard.edu/abs/1975ApJ...195..157C}
}

@ARTICLE{Stevens1994,
       author = {{Stevens}, Ian R. and {Pollock}, A.~M.~T.},
        title = "{Stagnation-point flow in colliding-wind binary systems}",
      journal = {\mnras},
         year = 1994,
       volume = {269},
       number = {2},
        pages = {226-234},
          doi = {10.1093/mnras/269.2.226},
       adsurl = {https://ui.adsabs.harvard.edu/abs/1994MNRAS.269..226S}
}

@ARTICLE{Gayley1997,
       author = {{Gayley}, K.~G. and {Owocki}, S.~P. and {Cranmer}, S.~R.},
        title = "{Sudden Radiative Braking in Colliding Hot-Star Winds}",
      journal = {\apj},
         year = 1997,
       volume = {475},
       number = {2},
        pages = {786-797},
          doi = {10.1086/303573},
       adsurl = {https://ui.adsabs.harvard.edu/abs/1997ApJ...475..786G}
}

@ARTICLE{Anders1989,
   author = {{Anders}, E. and {Grevesse}, N.},
    title = "{Abundances of the elements: Meteoritic and solar}",
  journal = {\gca},
     year = 1989,
   volume = {53},
   number = {1},
    pages = {197-214},
      doi = {10.1016/0016-7037(89)90286-X}
}

@ARTICLE{Russell2016,
       author = {{Russell}, Christopher M.~P. and {Corcoran}, Michael F. and {Hamaguchi}, Kenji and {Madura}, Thomas I. and {Owocki}, Stanley P. and {Hillier}, D. John},
        title = "{Modelling the Central Constant Emission X-ray component of {\ensuremath{\eta}} Carinae}",
      journal = {\mnras},
         year = 2016,
        month = may,
       volume = {458},
       number = {3},
        pages = {2275-2287},
          doi = {10.1093/mnras/stw339},
archivePrefix = {arXiv},
       eprint = {1603.01629},
 primaryClass = {astro-ph.SR},
       adsurl = {https://scixplorer.org/abs/2016MNRAS.458.2275R}
}

@ARTICLE{Sander2020,
       author = {{Sander}, Andreas A.~C. and {Vink}, J.~S. and {Hamann}, W.-R.},
        title = "{Driving classical Wolf-Rayet winds: a {\ensuremath{\Gamma}}- and Z-dependent mass-loss}",
      journal = {\mnras},
         year = 2020,
        month = jan,
       volume = {491},
       number = {3},
        pages = {4406-4425},
          doi = {10.1093/mnras/stz3064},
archivePrefix = {arXiv},
       eprint = {1910.12886},
 primaryClass = {astro-ph.SR},
       adsurl = {https://scixplorer.org/abs/2020MNRAS.491.4406S}
}

@ARTICLE{Petruk2018,
       author = {{Petruk}, O. and {Kuzyo}, T. and {Orlando}, S. and {Pohl}, M. and {Miceli}, M. and {Bocchino}, F. and {Beshley}, V. and {Brose}, R.},
        title = "{Post-adiabatic supernova remnants in an interstellar magnetic field: oblique shocks and non-uniform environment}",
      journal = {\mnras},
         year = 2018,
        month = sep,
       volume = {479},
       number = {3},
        pages = {4253-4270},
          doi = {10.1093/mnras/sty1750},
archivePrefix = {arXiv},
       eprint = {1806.11396},
 primaryClass = {astro-ph.HE},
       adsurl = {https://scixplorer.org/abs/2018MNRAS.479.4253P}
}

@ARTICLE{Petruk2016,
       author = {{Petruk}, O. and {Kuzyo}, T. and {Beshley}, V.},
        title = "{Post-adiabatic supernova remnants in an interstellar magnetic field: parallel and perpendicular shocks}",
      journal = {\mnras},
         year = 2016,
        month = mar,
       volume = {456},
       number = {3},
        pages = {2343-2353},
          doi = {10.1093/mnras/stv2746},
archivePrefix = {arXiv},
       eprint = {1511.06156},
 primaryClass = {astro-ph.HE},
       adsurl = {https://scixplorer.org/abs/2016MNRAS.456.2343P}
}

@ARTICLE{Zhekov2007,
       author = {{Zhekov}, Svetozar A.},
        title = "{Colliding stellar wind models with non-equilibrium ionization: X-rays from WR 147}",
      journal = {\mnras},
         year = 2007,
        month = dec,
       volume = {382},
       number = {2},
        pages = {886-894},
          doi = {10.1111/j.1365-2966.2007.12450.x},
archivePrefix = {arXiv},
       eprint = {0709.1686},
 primaryClass = {astro-ph},
       adsurl = {https://scixplorer.org/abs/2007MNRAS.382..886Z}
}

@MISC{ChiantiPy,
       author = {{Dere}, Ken},
        title = "{ChiantiPy: Python package for the CHIANTI atomic database}",
 howpublished = {Astrophysics Source Code Library, record ascl:1308.017},
         year = 2013,
        month = aug,
          eid = {ascl:1308.017},
archivePrefix = {ascl},
       eprint = {1308.017},
       adsurl = {https://scixplorer.org/abs/2013ascl.soft08017D}
}

@ARTICLE{Dere1997,
       author = {{Dere}, K.~P. and {Landi}, E. and {Mason}, H.~E. and
                 {Monsignori Fossi}, B.~C. and {Young}, P.~R.},
        title = "{CHIANTI - an atomic database for emission lines. I. Wavelengths greater than 50 {\AA}}",
      journal = {\aaps},
         year = 1997,
        month = oct,
       volume = {125},
       number = {1},
        pages = {149-173},
          doi = {10.1051/aas:1997368},
       adsurl = {https://ui.adsabs.harvard.edu/abs/1997A&AS..125..149D}
}

@ARTICLE{Dere2023,
       author = {{Dere}, K.~P. and {Del Zanna}, G. and {Young}, P.~R. and {Landi}, E.},
        title = "{CHIANTI---An Atomic Database for Emission Lines. XVII. Version 10.1: Revised Ionization and Recombination Rates and Other Updates}",
      journal = {\apjs},
         year = 2023,
       volume = {268},
       number = {2},
          eid = {52},
        pages = {52},
          doi = {10.3847/1538-4365/acec79},
archivePrefix = {arXiv},
       eprint = {2305.15221},
       adsurl = {https://ui.adsabs.harvard.edu/abs/2023ApJS..268...52D}
}

@BOOK{Spitzer1962,
       author = {{Spitzer}, L.},
        title = "{Physics of Fully Ionized Gases}",
    publisher = {Interscience},
      address = {New York},
         year = 1962,
       adsurl = {https://scixplorer.org/abs/1962pfig.book.....S}
}

@ARTICLE{CastorLamers1979,
       author = {{Castor}, J.~I. and {Lamers}, H.~J.~G.~L.~M.},
        title = "{An atlas of theoretical P Cygni profiles}",
      journal = {\apjs},
         year = 1979,
       volume = {39},
        pages = {481},
          doi = {10.1086/190583}
}

@BOOK{LamersCassinelli1999,
       author = {{Lamers}, Henny J.~G.~L.~M. and {Cassinelli}, Joseph P.},
        title = "{Introduction to Stellar Winds}",
    publisher = {Cambridge University Press},
         year = 1999,
       adsurl = {https://scixplorer.org/abs/1999isw..book.....L}
}

@ARTICLE{Gayley1995,
       author = {{Gayley}, K.~G.},
        title = "{An Improved Line-Strength Parameterization in Hot-Star Winds}",
      journal = {\apj},
         year = 1995,
       volume = {454},
        pages = {410},
          doi = {10.1086/176492},
       adsurl = {https://ui.adsabs.harvard.edu/abs/1995ApJ...454..410G}
}

@ARTICLE{Pauldrach1986,
       author = {{Pauldrach}, A. and {Puls}, J. and {Kudritzki}, R.~P.},
        title = "{Radiation-driven winds of hot luminous stars. Improvements of the theory and first results.}",
      journal = {\aap},
         year = 1986,
        month = aug,
       volume = {164},
        pages = {86-100},
       adsurl = {https://scixplorer.org/abs/1986A&A...164...86P}
}

@ARTICLE{Friend1986,
       author = {{Friend}, D.~B. and {Abbott}, D.~C.},
        title = "{The Theory of Radiatively Driven Stellar Winds. III. Wind Models with Finite Disk Correction and Rotation}",
      journal = {\apj},
         year = 1986,
       volume = {311},
        pages = {701},
          doi = {10.1086/164809},
       adsurl = {https://ui.adsabs.harvard.edu/abs/1986ApJ...311..701F}
}

@ARTICLE{Verner1995,
       author = {{Verner}, D.~A. and {Yakovlev}, D.~G.},
        title = "{Analytic FITS for partial photoionization cross sections.}",
      journal = {\aaps},
         year = 1995,
       volume = {109},
        pages = {125-133},
       adsurl = {https://ui.adsabs.harvard.edu/abs/1995A&AS..109..125V}
}

@ARTICLE{Verner1996,
       author = {{Verner}, D.~A. and {Ferland}, G.~J. and {Korista}, K.~T. and {Yakovlev}, D.~G.},
        title = "{Atomic Data for Astrophysics. II. New Analytic FITS for Photoionization Cross Sections of Atoms and Ions}",
      journal = {\apj},
         year = 1996,
       volume = {465},
        pages = {487},
          doi = {10.1086/177435},
       adsurl = {https://ui.adsabs.harvard.edu/abs/1996ApJ...465..487V}
}

@ARTICLE{Dere2009,
       author = {{Dere}, K.~P. and {Landi}, E. and {Young}, P.~R. and {Del Zanna}, G. and {Landini}, M. and {Mason}, H.~E.},
        title = "{CHIANTI - an atomic database for emission lines. IX. Ionization rates, recombination rates, ionization equilibria for the elements hydrogen through zinc and updated atomic data}",
      journal = {\aap},
         year = 2009,
       volume = {498},
       number = {3},
        pages = {915-929},
          doi = {10.1051/0004-6361/200911712},
       adsurl = {https://ui.adsabs.harvard.edu/abs/2009A&A...498..915D}
}

\begin{appendix}

\section{Numerical setup of the HD models}
\label{app:numerics}

\begin{figure*}[!ht]
\centering
\includegraphics[width=\textwidth]{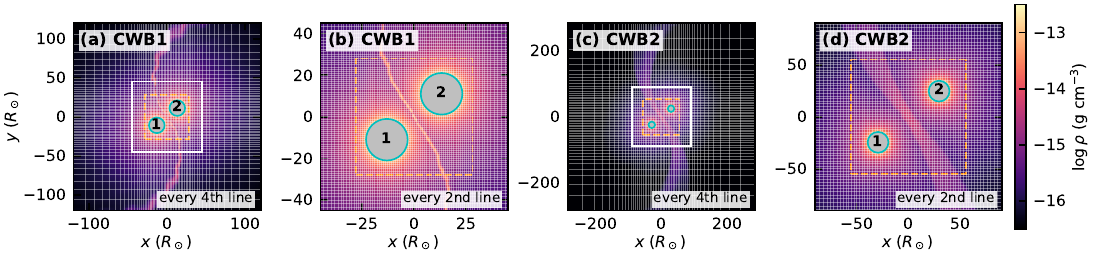}
\caption{Computational grids of CWB1 ($\Delta x = 0.5\,\Rsun$; a, b) and CWB2 (c, d) in the orbital plane (corotating frame), overlaid on the density at $t \approx 1.2$ and $1.0\,P_{\rm orb}$, respectively. (a, c) Full domain, showing every 4th grid line; (b, d) central region (square in a and c), showing every 2nd grid line. Gray circles: stars; dashed orange square: uniform-grid region. Outside it, the cells grow geometrically up to 3.9 (CWB1) and $12.2\,\Rsun$ (CWB2) at the domain boundaries; along $z$, the uniform region spans $|z| < 12.5$ and $20\,\Rsun$, respectively. CWB1-LR and CWB1-HR differ only in the cell size of the uniform region.}
\label{fig:grid}
\end{figure*}

We solved the equations of Sect.~\ref{sect:models} with \textsc{pluto} (version 4.4, patch 4), using the Harten--Lax--van Leer (HLL) Riemann solver, piecewise-linear reconstruction with the van Leer limiter (minmod in shocked zones), second-order Runge--Kutta time integration, and a Courant number of 0.25. Outside shocks, the entropy rather than the total energy is evolved, to prevent spurious heating of the cold, highly supersonic winds. Radiative losses are included by operator splitting, and the gravitational, radiative, and inertial accelerations (Eq.~\ref{eq:gtot}) are applied as body forces. The radiative forces are computed once per stage using the velocity field at its beginning; velocity gradients across the boundaries of the subdomains of the parallel (MPI) decomposition use values from the preceding stage.

The grids are Cartesian, with a uniform central region that contains the stars and the WCR, and geometrically stretched cells outside (Table~\ref{tab:testpar}, Fig.~\ref{fig:grid}). In the resolution study of CWB1, only the central region is refined, while the outer cells keep approximately the same physical size, so that the test isolates the resolution of the WCR. Initially, each cell outside the stars is filled with the unperturbed wind of the nearest star (Eq.~\ref{eq:betalaw}, $\rho = \dot{M}/4\pi r^2 v$), expressed in the corotating frame.

\subsection{Corotating frame} 
Since the rotating-frame module of \textsc{pluto}~4.4 supports only curvilinear coordinates, we included the Coriolis and centrifugal accelerations in the body force (Eq.~\ref{eq:gtot}); we verified the implementation against the analytic inertial accelerations to machine precision. The corotating frame avoids two numerical artifacts of inertial-frame simulations of close binaries: the stellar boundaries, moving across the grid at the orbital speed, inject excess mass, and a collapsed shell only a few cells thick is sensitive to its orientation relative to the grid, so that its rotation produces a spurious modulation of the kinetic power entering the shocks with period $P_{\rm orb}/4$. In the corotating frame, the WCR is fixed relative to the grid; we place the stars along a line at $\phi_0 = 40\degr$ from the $x$ axis, so that the line of centers is not aligned with the grid axes. At the outer boundaries, the inertial velocity is extrapolated with zero gradient. The mass inflow through the boundaries is 1.6\% of the outflow in CWB1, whose corners move at $\approx 2900\,\kms$ in the corotating frame, and 0.006\% in CWB2.

\section{Gravity and radiative forces}
\label{app:forces}

In 3D models of a whole binary, the radiative forces must be computed locally, since a non-local radiative transfer in the structured flow is computationally unfeasible, and the subsonic launching region of the winds (scale height $\sim 0.01\,R_*$) cannot be resolved. We therefore prescribe the driving of each wind with a velocity law, and compute the line force of each star on the companion's wind in the Sobolev approximation, with effective CAK parameters.

\subsection{Gravity} 

Each star exerts the gravitational acceleration
\begin{equation}
\vec{g}_{{\rm grav},i} =
-\frac{G M_i r_i\,\hat{\vec{n}}_i}
{(r_i^2 + \varepsilon^2)^{3/2}}~,
\end{equation}
where $G$ is the gravitational constant, $M_i$ the stellar mass, and the softening length $\varepsilon = 0.1\,R_*$ keeps the acceleration finite inside the stars.

\subsection{Wind driving} 
We prescribe the radiative force that produces, for an isolated, spherical wind, the velocity law \citep{CastorLamers1979, LamersCassinelli1999}
\begin{equation}
v(r) = v_\infty \left(1 - b\,\frac{R_*}{r}\right)^{\beta}~, \qquad
b = 1 - \left(\frac{v_0}{v_\infty}\right)^{1/\beta}~,
\label{eq:betalaw}
\end{equation}
where $v_\infty$ is the terminal velocity and $\beta$ the velocity-law exponent ($v(R_*) = v_0$). The steady momentum equation then requires $g_{\rm rad} = GM_*/r^2 + a_\beta(r)$, with $a_\beta = \beta v_\infty^2 b (R_*/r^2)(1 - bR_*/r)^{2\beta-1}$. Star~$i$ applies this acceleration along $\hat{\vec{n}}_i$ to the mass fraction $\xi_i$ of its own wind in each cell ($\xi_1=C_1$, $\xi_2=1-C_1$), multiplied by $f(T)=[1+(T/10^6\,{\rm K})^8]^{-1}$ ($T$ being the mean temperature). Since $a_\beta$ represents the line driving of the wind, $f(T)$, a smooth version of the cutoff at $10^6$\,K adopted by \citet{Pittard2009} and \citet{Parkin2011}, switches it off in the hot shocked plasma, which is too highly ionized to be line driven.

\subsection{Radiative inhibition and braking} 

Star~$j$ exerts on the wind of the companion (star~$i$) the force per unit mass, in the effective CAK formalism and Sobolev approximation,
\begin{equation}
\vec{g}_{{\rm rad},j} = \xi_i\,\Gamma_{{\rm e},j}\, \frac{G M_j}{r_j^2}
\left[ 1 + f_{\rm br}\, f(T)\, \mathcal{M}(t_j)\, H(-\vec{u}\cdot\hat{\vec{n}}_j) \right] \hat{\vec{n}}_j~,
\label{eq:radforce}
\end{equation}
where $\Gamma_{{\rm e},j} = \sigma_{\rm e} L_j/(4\pi c\, G M_j)$ is the electron-scattering Eddington factor, $c$ the speed of light, $L_j$ the luminosity, $\sigma_{\rm e} = 0.2\,(1+X)\,{\rm cm^2\,g^{-1}}$, $X$ the hydrogen mass fraction, $\mathcal{M}(t)=\min(k\,t^{-\alpha},\,\mathcal{M}_{\rm max})$ the force multiplier, with $k$ and $\alpha$ the effective CAK parameters and $\mathcal{M}_{\rm max}$ its maximum value, $H$ the Heaviside function, $f_{\rm br}$ a factor that scales the line force of the companion, and
\begin{equation}
t_j = \frac{\sigma_{\rm e}\,\rho\,v_{\rm th}}
{|\hat{\vec{n}}_j\cdot(\nabla\vec{u})\cdot\hat{\vec{n}}_j|}~,
\label{eq:tcak}
\end{equation}
with $v_{\rm th}$ the thermal speed of hydrogen at the stellar effective temperature. For the O-type test models, the Sobolev approximation with effective CAK parameters is the standard description of line driving. In the dense winds of WR stars, the CAK description fails in the deep launching layers \citep{Sander2020}; there, the prescribed velocity law avoids modeling these layers, and only the line force of the companion on the outer, supersonic wind is computed.

For synchronous rotation, $\vec{u}\cdot\hat{\vec{n}}_j$ and the projected velocity gradient are the same in the corotating and inertial frames. The function $H$ restricts the line force to gas moving towards star~$j$, the regime of inhibition and braking, for which we adopt the point-source approximation; for gas moving away from star~$j$, only electron scattering is retained. Without this restriction, the companion's line force would accelerate the rarefied gas at the wings of the WCR, where $\mathcal{M}$ saturates, to unphysical speeds. We adopt $\mathcal{M}_{\rm max}=2000$ \citep{Gayley1995}. The parameters $k$ and $\alpha$ are calibrated by requiring the line force of each star on its own wind, including the finite-disk correction \citep{Pauldrach1986, Friend1986}, to reproduce the acceleration prescribed by Eq.~\ref{eq:betalaw}, with a least-squares fit over $1.05$--$10\,R_*$; for the test models, $\alpha = 0.653$ and $k = 0.054$, with a maximum deviation of 18\% from the required force multiplier. At fixed velocity law, $k \propto \dot{M}^{\alpha}$, so that the line force of the companion on a given velocity field does not depend on $\dot{M}$. This prescription is not fully self-consistent: the wind driving does not respond to changes in the velocity gradient induced by the companion, and we neglect the occultation of the radiation of each star by its companion and the dependence of the line force on the ionization state, except for its suppression in hot gas. The treatment of braking is uncertain: the point-source approximation overestimates it near the stellar surface \citep{Gayley1997}, and the braking region is not resolved; $f_{\rm br}$ allows the sensitivity of the results to be explored.

\section{Electron heating and ionization time}
\label{app:electrons}

Collisionless shocks heat electrons less efficiently than ions, and $T_{\rm e}$ may remain below $T$ for some time after the shock. Since the X-ray emission depends on $T_{\rm e}$ and on the ionization state, the HD model must follow both. We implemented in \textsc{pluto} an improved version of the method of \citet{Orlando2015}. The electron entropy $s_{\rm e} = p_{\rm e}/\rho^\gamma$, with $p_{\rm e}$ the electron pressure, is advected as a passive tracer and conserved away from shocks, apart from the Coulomb exchange. Shocked cells are identified by converging flow ($\nabla\cdot\vec{u}<0$), the pressure-jump criterion of \textsc{pluto} (total jump across the neighbors $> 5\,p_{\min}$, with $p_{\min}$ the lowest pressure among them), and $T>10^6$\,K. In these cells, $p_{\rm e}$ is set to the larger of its advected value and that corresponding either to $k_{\rm B}T_{\rm e}=0.3$\,keV, as inferred by \citet{Ghavamian2007} for shocks faster than $\approx 400\,\kms$ (default), or to a fixed ratio $\zeta = T_{\rm e}/T_{\rm i}$ chosen by the user, where $T_{\rm i}$ is the ion temperature.

Downstream, electrons equilibrate with ions through Coulomb collisions, ${\rm d}T_{\rm e}/{\rm d}t = \nu_{\rm ei}(T_{\rm i}-T_{\rm e})$, with $T_{\rm i}$ from the conservation of thermal energy and the collision frequency $\nu_{\rm ei}$ and the Coulomb logarithm from \citet{NRL}. We adopt $n_{\rm e}=Z_{\rm eff}n_{\rm i}$, with $n_{\rm i}$ the ion density, and approximate the plasma as a single ion species of charge $Z_{\rm eff}$ and mass $m_{\rm p}$ (the proton mass), which overestimates $\nu_{\rm ei}$ by $\approx 20\%$ for a solar composition. The equilibration is integrated over each time step with the analytic, energy-conserving solution of \citet{Spitzer1962}, with a constant Coulomb logarithm; this solution agrees with a direct integration within 4\% for $T_{\rm e}/T$ between 0.01 and 0.5 and $n_{\rm i} = 10^8$--$10^{12}$\,cm$^{-3}$. The radiative losses are evaluated at $T_{\rm e}$; heating downstream of the shock and thermal conduction are neglected. Behind a shock of $1000\,\kms$, for the solar composition of the test models, $T_{\rm e}$ reaches $0.9\,T$ at $n_{\rm e}t\approx 3.4\times10^{11}$\,s\,cm$^{-3}$, i.e., after $\approx 2\times10^{-3}$ of the cooling time, a ratio nearly independent of density: in radiative WCRs, the region out of equilibrium is not resolved by the grid.

The ionization time, $\tau=\int n_{\rm e}\,{\rm d}t$, is accumulated in a second passive tracer while $T_{\rm e}>10^6$\,K, and reset to zero below this threshold. For plasma shocked again before cooling, $\tau$ measures the cumulative age of the hot phase and can overestimate its ionization state. In a static uniform box, the tracer reproduces $n_{\rm e}t$ to $2\times10^{-7}$.

\section{Radiative cooling function}
\label{app:cooling}

The radiative losses are $n_{\rm e}n_{\rm H}\Lambda(T_{\rm e})$, with an optically thin cooling function in collisional ionization equilibrium (CIE). To ensure consistency between the dynamics and the X-ray synthesis, $\Lambda$ must be computed for the same abundances as the spectral tables used in the synthesis (Sect.~\ref{sect:grid_tables}). We computed $\Lambda$ with CHIANTI~10.1 \citep{Dere1997, Dere2023} through ChiantiPy \citep{ChiantiPy}, for all elements from H to Zn (free--free, free--bound, two-photon, and line emission), between $10^4$ and $10^9$\,K, in the normalization used by \textsc{pluto}, with the tool \texttt{mk\_cooltable.py} of the XCAPE distribution, which combines the per-element losses for any composition (validation: the table of our runs is reproduced within 0.02\%). For the test models, we adopted the solar abundances of \citet{Anders1989}. The losses are set to zero below $10^4$\,K, where CIE is not appropriate for the photoionized winds and their cooling does not affect the X-ray emission. As a check, the same procedure applied to a non-solar composition reproduces a table computed independently in shape within 0.4\% between $10^4$ and $10^9$\,K.

\section{Photon tables and validation of the absorption}
\label{app:photon}

XSPEC provides spectral tables already folded through the response. We recovered the photon spectra $F_{T_{\rm e},\tau}(E)$ by Richardson--Lucy deconvolution \citep{Richardson1972, Lucy1974}, which keeps them positive, either from a single unabsorbed table or jointly from tables absorbed by several columns. The cross sections are those of neutral gas-phase absorbers \citep[atomic data of][]{Elam2002} with the abundances of the spectral tables, multiplied by a smooth correction factor fitted to the absorbed XSPEC tables ($\leq 2\%$ above 0.7\,keV), which accounts for the differences with the TBABS absorption model of XSPEC \citep[e.g., grains and molecules;][]{Wilms2000}; the local column can optionally be computed with a different composition. In this paper, both columns are computed with the abundances of \citet{Anders1989}.

\label{sect:valid_abs}The photon tables reproduce the absorbed XSPEC tables within 1--2\% up to $N_{\rm H} = 10^{23}$\,cm$^{-2}$ and within 3\% at $3\times10^{23}$\,cm$^{-2}$, also for columns not used in the reconstruction. In CWB1, the columns to 300 hot cells agree with those obtained by ray marching with steps of $h/40$, with $h$ the local cell size, within $4\times10^{-4}$ (95th percentile), and the occultation is identical. The columns per temperature bin agree with ray marching within $10^{-3}$; the binning changes the band transmission by less than 2.2\% in [0.5, 2]\,keV and 0.15\% in [2, 8]\,keV (95th percentiles) with respect to $\mathcal{R}$ evaluated at the temperature of each cell, for random LoSs through gas between $10^4$ and $10^8$\,K with columns up to $10^{23}$\,cm$^{-2}$; with $\mathcal{R} = 1$, the synthesis reproduces the neutral absorber exactly.

\section{Validation of the sub-grid model and emission synthesis}
\label{app:valid}

\begin{figure*}
\centering
\includegraphics[width=0.85\textwidth]{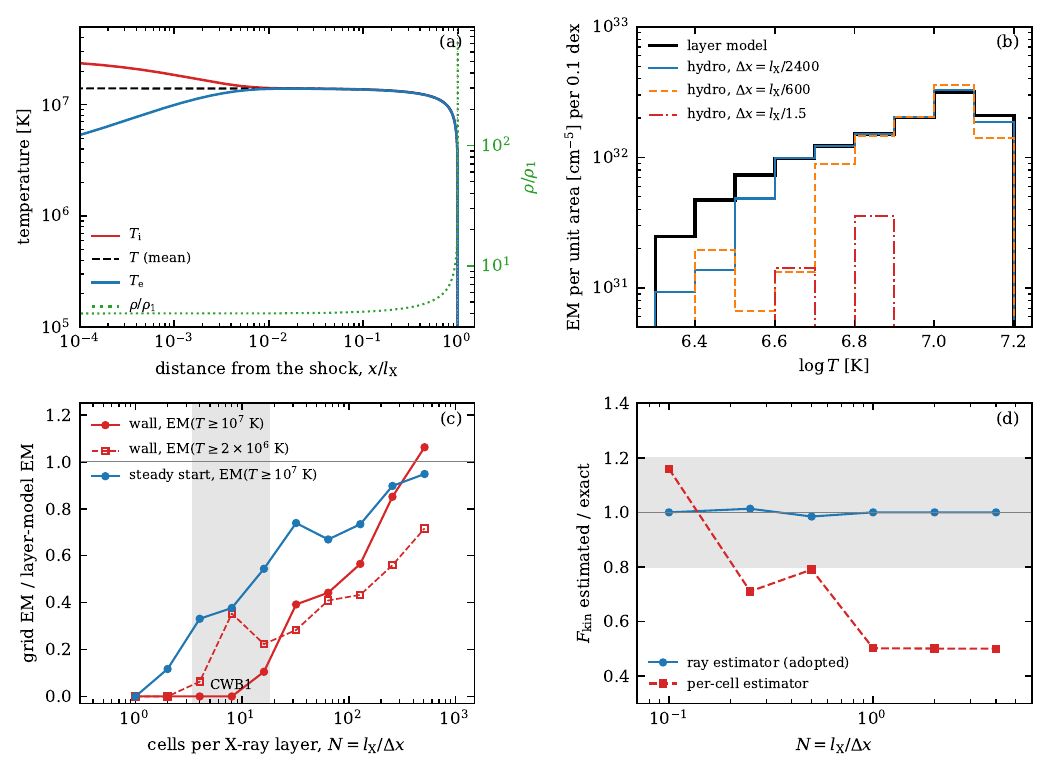}
\caption{1D tests of the sub-grid model ($w_1 = 1000\,\kms$, $\rho_1 = 10^{-13}\,{\rm g\,cm^{-3}}$, cooling function of the test models). (a) Structure of the steady layer: ion, electron, and mean temperatures, and density, vs the distance from the shock in units of $l_{\rm X}$. (b) EM distribution of the layer model (black) and of time-dependent 1D HD calculations with $\Delta x = l_{\rm X}/2400$, $l_{\rm X}/600$, and $l_{\rm X}/1.5$, averaged over $0.6\,t_{\rm cool}$ (single temperature; no cooling below $10^6$\,K). (c) Fraction of the EM of the layer model recovered by the grid vs cells per $l_{\rm X}$, for a shock formed by the collision of two equal flows (red) and for a calculation started from the steady solution (blue); gray band: range of the cooling layers that dominate the emission of the test model CWB1 (Sect.~\ref{sect:tests_grid}). (d) Kinetic power entering the shock from the ray-based elements and from a cell-based estimator, relative to the exact value, for two flows of unequal densities; gray band: $\pm 20\%$.}
\label{fig:tests1d}
\end{figure*}

\begin{table*}
\caption{Validation tests of the sub-grid model and of the synthesis.}
\label{tab:tests}
\centering
\small
\begin{tabular}{l p{0.52\textwidth} l}
\hline\hline
Test & Quantity & Result \\
\hline
Layer: energy & radiated + residual kinetic power vs $\rho_1w_1^3/2$ & $\leq 2\times10^{-10}$ (relative) \\
Layer: scaling & EM$/\rho_1$ and $l_{\rm X}\rho_1$ for $\rho_1$ varied by 10 & constant \\
Layer: tables & interpolated vs direct EM and $l_{\rm X}$ & $\leq 0.9\%$ \\
Layer: truncation & truncated vs direct EM ($\theta = 0.03$--3) & $\leq 0.3\%$ \\
Layer vs 1D hydro & EM($T \geq 4\times10^6$\,K), $\Delta x = l_{\rm X}/2400$, $l_{\rm X}/600$, $l_{\rm X}/1.5$ & 0.99, 0.94, 0.04 \\
Grid resolution (wall) & EM($T \geq 10^7$\,K) of the grid, 16, 32, 128, 512 cells per $l_{\rm X}$ & 0.11, 0.39, 0.57, 1.06 \\
Elements, 1D & $L_{\rm kin}$ of the rays vs exact, 0.1--4 cells per $l_{\rm X}$ & 0.98--1.01 \\
Elements, 3D synthetic WCR & $L_{\rm kin}$ and mass flux vs exact (uniform, nonuniform grid) & 0.999--1.007 \\
Elements, static shock & $L_{\rm kin}$ vs exact, shock at rest in the corotating frame & 0.976--0.997 \\
Elements, CWB1 & mass flux vs mass-loss rate of the shocked wind; corotating-frame estimator & 1.04; 1.03 \\
Elements, CWB1 & $L_{\rm kin}$; count rate, $8\times10^4$ vs $4\times10^4$ rays per star & 0.993; 1.002 \\
$n_{\rm res}$, CWB1, CWB2 & count rate, $n_{\rm res} = 512$ vs 128 & 1.000, 1.000 \\
Density threshold, CWB1, CWB2 & count rate, grid cells with $n_{\rm e} > 10^2$ vs $> 10^8$\,cm$^{-3}$ & $\leq 1.0002$, $\leq 1.019$ \\
Maps, CWB1 & count rate of the maps vs spectra & $1+2\times10^{-9}$ \\
Ionized absorber & neutral cross section, \citet{Verner1996} vs tables, 0.7--10\,keV & $\leq 1.4\%$ (95\% of bins) \\
Ionized absorber & columns per $T$ bin vs ray marching & $\leq 10^{-3}$ \\
Ionized absorber & band transmission, $T$ bins vs exact $T$, [0.5, 2], [2, 8]\,keV & $\leq 0.022$, $\leq 0.0015$ (95\%) \\
Ionized absorber, CWB1 & spectra with $\mathcal{R} = 1$ vs neutral absorber & identical \\
Installation test & EM; spectrum above 2\,keV vs analytic (hot sphere) & $6\times10^{-8}$; $9\times10^{-4}$ \\
2D WCR, O6V & $L_{\rm kin}$ vs ballistic reference, $h = 0.25$, 0.125, $0.0625\,\Rsun$ & 0.99, 0.99, 1.02 \\
2D WCR, O6V & count rate, $h = 0.0625$ vs $0.25\,\Rsun$ & 1.045 \\
\hline
\end{tabular}
\tablefoot{Ratios to the reference values unless stated otherwise; $\theta=t/t_{\rm cool}$; $h$ is the cell size.}
\end{table*}

The validation tests of the sub-grid model and emission synthesis are summarized in Table~\ref{tab:tests} and distributed with the code. The 1D tests use the cooling function of the corresponding test models.

\subsection{1D tests of the layer model and shock elements}
\label{app:valid_1d}

The layer model conserves energy to high accuracy and reproduces the EM distribution of a time-dependent 1D HD calculation of the same shock (same cooling function, single temperature) to within 1\% when the grid resolves the cooling length $l_{\rm X}$ (Fig.~\ref{fig:tests1d}b). For coarser grids, the agreement deteriorates as the cooling layer becomes unresolved. In a collision of two flows (wall problem), where the shock forms dynamically as in a 3D model, approximately 300--500 cells per $l_{\rm X}$ are required with our numerical scheme to recover the EM above $10^7$\,K, while resolutions of a few tens of cells recover less than half of it (11\% and 39\% with 16 and 32 cells) (Fig.~\ref{fig:tests1d}c).

The ray-based elements recover the exact incoming kinetic power to within $\approx2\%$ over the tested range of resolutions, including when the shell moves. In contrast, a cell-based estimator that derives $w_1$ from velocity jumps across unresolved shocks can be biased by up to a factor of 2 (Fig.~\ref{fig:tests1d}d). The elements also reproduce the kinetic power and mass flux in synthetic 3D WCRs, including on nonuniform grids and for a shock at rest in the corotating frame. In CWB1, they recover the mass-loss rate of the shocked winds to within 4\%, and the kinetic power is insensitive to a factor-of-two change in the number of rays (Table~\ref{tab:tests}).

\subsection{Choice of $n_{\rm res}$}
\label{app:valid_nres}

Adopting a threshold of the order of the 300--500 cells per $l_{\rm X}$ that the grid requires (Appendix~\ref{app:valid_1d}) would also assign to the sub-grid model layers that are partly resolved by the grid, whose emission would then be counted by both components. We therefore adopt $n_{\rm res}=128$ as a compromise. In both test models, 95\% of the shock elements have $l_{\rm X} < 30\,h$ with the default shock-velocity estimator, and the results are identical to those obtained with $n_{\rm res}=512$. In CWB2, the ray search returns elements only for the slower shocks in the WCR wings ($w_1 \leq 970\,\kms$, 95th percentile); the fast, adiabatic shocks near the apex ($w_1 \approx 1600\,\kms$) produce no elements: along the line of centers, the temperature rises to $(2$--$6)\times10^6$\,K in the 1--2 cells preceding the density jump, so that these rays (18\% of those of each star) are discarded as having hot upstream gas (Sect.~\ref{sect:subgrid_elements}), and the plasma is described by the grid (Sect.~\ref{sect:tests_grid}). The tests therefore do not constrain the threshold near 128, and its validity in other CWB regimes remains to be verified.

\subsection{Strongly radiative 2D colliding-wind models}
\label{app:valid_2d}

\begin{figure}
\centering
\includegraphics[width=\columnwidth]{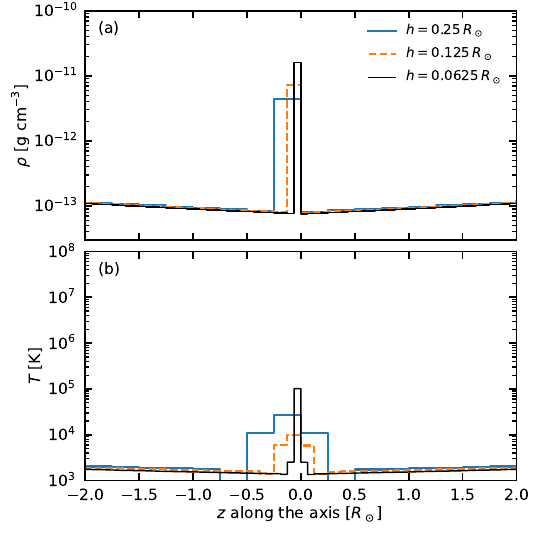}
\caption{2D test with O6V stars and $\dot{M}=2\times10^{-6}\,\Msunyr$ (stars on the $z$ axis at $z=\pm17.2\,\Rsun$) at $t\approx19$\,hr: density (a) and temperature (b) along the axis of symmetry near the apex, for cell sizes $h=0.25$, 0.125, and $0.0625\,\Rsun$.}
\label{fig:cwb2d}
\end{figure}

We tested the method on 2D cylindrical models of colliding winds, with two O6V stars on the symmetry axis and no orbital motion. The models were computed with \textsc{pluto}, using the same numerical scheme and cooling function as the 3D test models, stellar parameters as in Table~\ref{tab:testpar}, a separation of $34.3\,\Rsun$, $\beta=1$ velocity laws, and the gravity of the companion. To probe the regime in which the grid fails, we adopted $\dot{M}=2\times10^{-6}\,\Msunyr$, for which the shocks near the axis are strongly radiative. We considered cell sizes $h=0.25$, 0.125, and $0.0625\,\Rsun$, and analyzed the last 1.9\,hr of simulations lasting 19\,hr (Fig.~\ref{fig:cwb2d}). As a reference for the kinetic power, we integrated the trajectories of cold, pressureless wind material subject to the same forces, from the stellar surfaces to the contact discontinuity and within $35\degr$ of the axis.

At all resolutions, the WCR near the axis collapses into a cold shell approximately two cells thick, with no hot plasma resolved on the grid (Fig.~\ref{fig:cwb2d}). Consequently, the grid produces no X-ray emission, whereas the kinetic power estimated from the shock elements agrees with the ballistic reference to within 2\%, and the sub-grid count rate varies by only 4.5\% over a factor of four in resolution. Thus, in strongly radiative WCRs, increasing the grid resolution alone does not ensure reliable X-ray emission, because of the overcooling of cells that mix the two winds at the contact discontinuity \citep{ParkinPittard2010}. The sub-grid treatment instead provides a converged estimate of the emission over the tested resolutions.

\subsection{Energy budget and shock-velocity uncertainty in 3D}
\label{app:valid_energy}

In 3D models with orbital motion, thin-shell instabilities corrugate the WCR, making its velocity and normal more uncertain than in 2D. In strongly radiative WCRs, the shock-velocity estimators can be discriminated using an independent energy budget, because the kinetic power thermalized at the shocks is radiated locally. The radiative losses of the shocked plasma resolved by the grid and the enthalpy flux out of the region occupied by the shock elements then constrain the power available to the shocks.

In the partially radiative CWB1 model, however, these terms amount to $1.2\times10^{34}$\,erg\,s$^{-1}$, below the kinetic powers estimated by both methods. This does not violate energy conservation: part of the thermal energy of the shocked plasma is converted back into kinetic energy as the gas expands along the WCR. The energy budget therefore cannot provide an independent upper limit on the shock power in this regime. We consequently treat the spread between the two shock-velocity estimators as a systematic uncertainty (Sect.~\ref{sect:tests_syst}).

\subsection{Validation of emission synthesis and absorption}
\label{app:valid_synthesis}

The remaining tests in Table~\ref{tab:tests} concern the interpolation and truncation of the layer tables, the consistency of maps and spectra, the ionized absorber (Appendix~\ref{app:photon}), and an installation test that compares the synthesis of a uniform hot sphere with the analytic EM and spectrum.

\end{appendix}

\end{document}